%% file: main.tex
\documentclass[11pt]{article}
\usepackage[T1]{fontenc}
\usepackage{lmodern}
\usepackage[letterpaper,margin=0.88in]{geometry}
\usepackage{amsmath,amssymb,amsthm,mathtools,booktabs,array,needspace,placeins}
\usepackage{tikz}
\usetikzlibrary{arrows.meta,calc,positioning,patterns}
\usepackage[hidelinks]{hyperref}

\definecolor{proofblue}{HTML}{194C7D}
\definecolor{proofturq}{HTML}{00767A}
\definecolor{prooforange}{HTML}{B04D23}
\definecolor{prooflight}{HTML}{EEF5FA}
\tikzset{mainline/.style={proofblue,very thick}, designated/.style={circle,draw=proofblue,fill=proofblue,inner sep=2.3pt}, offmark/.style={circle,draw=prooforange,fill=white,line width=.9pt,inner sep=2.2pt}, note/.style={font=\small,align=center}, >=Stealth}
\newtheorem{theorem}{Theorem}
\newtheorem{lemma}[theorem]{Lemma}

\theoremstyle{definition}

\newcommand{\Pclass}{\mathsf P}
\newcommand{\NP}{\mathsf{NP}}

\newcommand{\OPT}{\operatorname{OPT}}

\graphicspath{{figures/}}
\allowdisplaybreaks[1]
\hypersetup{pdftitle={Inapproximability of Hitting Lines, Point Line Cover, and Point Guarding},pdfsubject={Approximation hardness of geometric covering problems},pdfauthor={Rathish Das, Hao Sun, Shallu Tomer}}

\title{Ruling Out Constant-Factor Approximations for Hitting Lines and Point Guarding}
\author{%
  Rathish Das, Hao Sun, and Shallu Tomer\\[0.35em]
  \normalsize University of Houston\\[0.2em]
  \small\texttt{\{rathish, hsun33, stomer\}@cougarnet.uh.edu}%
}
\date{}

\begin{document}
\maketitle
\begin{abstract}
Hitting Lines, its dual Point Line Cover, and Point Guarding are fundamental problems in computational geometry. A longstanding question is whether any of them admits a polynomial-time constant-factor approximation. We show that for each of the three problems and every fixed constant \(\rho \ge 1\), approximating the optimum within a factor of \(\rho\) is strongly NP-hard. 
\end{abstract}

\section{Introduction}
Hitting Lines, its dual Point Line Cover, and Point Guarding are
fundamental problems in computational
geometry~\cite{BrodenHammarNilsson2001,DeBergEtAl2008,DumitrescuJiang2015,AbrahamsenAdamaszekMiltzow2022}.
In all three, the goal is to cover every demand using as few locations
or facilities as possible, taking advantage of choices that can serve
several demands at once. In \emph{Hitting Lines}, given a finite set of
planar lines specified by rational equations, we seek the fewest points
such that each input line contains a chosen point. Interchanging the
roles of points and lines gives \emph{Point Line Cover}, in which we seek
the fewest lines whose union contains a given finite set of planar points
with rational coordinates~\cite{MegiddoTamir1982,DumitrescuJiang2015}.
In \emph{Point Guarding}, we seek the fewest guards in a closed simple
polygon $P$ such that every point of $P$ is visible from a guard. A guard
at $g$ sees a point $p$ if the segment $\overline{gp}$ lies entirely in
$P$~\cite{DeBergEtAl2008,AbrahamsenAdamaszekMiltzow2022}.

These formulations model placement problems in facility location,
network monitoring, and surveillance. Hitting Lines gives an idealized
model for placing monitors in street, corridor, or tunnel networks,
where a station at a junction can serve several routes~\cite{Fekete2018}.
Through its dual, the same incidence relation describes the
exact-coverage case of planar linear facility location, where each
demand site must lie on a selected linear facility~\cite{MegiddoTamir1982}.
Point Guarding models camera and observer placement for indoor
surveillance and visual inspection, where a polygonal floor plan
constrains lines of sight~\cite{TokekarIsler2016,DeRezendeEtAl2016, AmitMitchellPacker2007}.

Hitting Lines and Point Line Cover admit polynomial-time
$O(\log m)$-approximations via greedy Set Cover, where $m$ is the
number of input lines or points,
respectively~\cite{Chvatal1979,DumitrescuJiang2015}. For Point Guarding,
Bonnet and Miltzow~\cite[Theorem~3]{BonnetMiltzow2017} gave a randomized
polynomial-time $O(\log\OPT)$-approximation on simple polygons with
integer vertex coordinates satisfying a general-position assumption,
where $\OPT$ denotes the minimum number of guards.

\emph{A long-standing question was whether these problems admit
polynomial-time constant-factor approximation algorithms in general.}
In 2000, Kumar, Arya, and Ramesh~\cite[Section~7]{KumarAryaRamesh2000}
asked whether Point Line Cover admits a sublogarithmic approximation
or has superconstant inapproximability. By duality, their question
also applies to Hitting Lines.
Dumitrescu and Jiang~\cite[Section~7]{DumitrescuJiang2015} explicitly
asked whether Point Line Cover admits a constant-factor approximation.
For freely placed point guards in simple polygons, Bonnet and
Miltzow~\cite[Section~4]{BonnetMiltzow2017} called for improved
approximation algorithms or inapproximability results under standard
complexity assumptions.

We resolve the constant-factor question for all three problems. For
every fixed $\rho\geq1$, approximating any of them within factor $\rho$
is strongly NP-hard under deterministic polynomial-time reductions.

The role of incidence is already clear in Hitting Lines. If no two of
the $m$ input lines are parallel and no three are concurrent, the
optimum is $\lceil m/2\rceil$, obtained by pairing lines and choosing
their intersections, with a single point for the remaining line if
$m$ is odd. With higher-order concurrencies, a single point can hit
many lines. Point--line duality turns these concurrencies into
collinearities.

Earlier spike reductions connect these incidences to visibility in a
simple polygon~\cite{BrodenHammarNilsson2001,BhattacharyaGhoshRoy2017}.
Each input line gives rise to a narrow triangular spike whose tip must
be seen. When one guard sees several tips, the corresponding lines
share a hitting point. Conversely, a hitting set yields guard
locations that see the entire polygon. We use a version with
polynomially bounded integer coordinates to transfer the full hardness
gap from Hitting Lines to Point Guarding.

The greedy bounds use finite candidate sets. For Hitting Lines,
pairwise intersections and one representative point per input line
suffice. For Point Line Cover, it suffices to use lines through pairs
of input points and one line through each input point. The bounded VC
dimension of point--line incidence also gives an
$O(\log\OPT)$-approximation, where $\OPT$ is the corresponding covering
optimum~\cite{BronnimannGoodrich1995,DumitrescuJiang2015}. Dumitrescu
and Jiang~\cite{DumitrescuJiang2015} showed that greedy can incur a
ratio of $\Omega(\log m)$. Brimkov~\cite{Brimkov2026} obtained
constant-factor guarantees on several classes of arrangements with
additional structure.

On the hardness side, Megiddo and Tamir~\cite{MegiddoTamir1982}
established NP-hardness and Brod\'en, Hammar, and
Nilsson~\cite{BrodenHammarNilsson2001} proved APX-hardness. The
reduction of Kratsch, Philip, and
Ray~\cite[Section~4]{KratschPhilipRay2016} maps a graph to a line
arrangement whose hitting optimum is exactly twice the vertex-cover
optimum. Combined with the 2026 factor-two hardness result for
Vertex Cover~\cite{VertexCoverFactorTwo2026}, this rules out every
fixed factor below two unless $\Pclass=\NP$. For the abstract
Set Cover problem in which any two sets intersect in at most one
element, Kumar, Arya, and Ramesh~\cite{KumarAryaRamesh2000} proved
logarithmic inapproximability under stronger complexity assumptions.
In a recent preprint, Brimkov~\cite[Remark 1]{Brimkov2026} also
discusses inapproximability for \textsc{Hitting Lines},
suggesting a connection with the hardness of \textsc{Set Cover}.
An important subtlety in this connection is the geometric realizability
of the underlying set systems. In particular, any two distinct points
in the plane can be incident to at most one common line, imposing
restrictions on the corresponding set system. Even abstract set systems
satisfying this pairwise intersection restriction need not admit a
realization by straight lines in the plane. Thus, the known
inapproximability results for general \textsc{Set Cover}, or even for
\textsc{Set Cover} with pairwise intersection at most one, do not
directly imply the corresponding hardness for \textsc{Hitting Lines}.
A central contribution of our work is to overcome this geometric
realizability barrier through a gap-preserving reduction that also
controls unintended incidences.

In Point Guarding, freely placed guards make even the choice of
candidate locations difficult. Deciding whether $k$ point guards suffice
is $\exists\mathbb{R}$-complete, and some polygons require irrational
coordinates in every optimal guard
placement~\cite{AbrahamsenAdamaszekMiltzow2022}. Vaezi and
Ghodsi~\cite{VaeziGhodsi2021} report a constant-factor approximation
for grid-restricted guards, with running time depending on the number
of grid cells. Das, Filtser, Katz, and Mitchell~\cite{DasFiltserKatzMitchell2025} gave a
bicriteria approximation for robustly guarding a simple polygon. For
a fixed robustness requirement, their algorithm uses at most a
constant times the optimum number of guards for that requirement and
guarantees coverage at a weaker robustness level. Eidenbenz, Stamm,
and Widmayer~\cite{EidenbenzStammWidmayer2001} proved APX-hardness for
simple polygons and logarithmic inapproximability for polygons with
holes under a stronger complexity assumption. Brod\'en, Hammar, and
Nilsson~\cite{BrodenHammarNilsson2001} showed that APX-hardness already
holds for polygons of link diameter at most two.

A polygon is \emph{weakly visible from an edge} if every point of the
polygon sees some point on that boundary edge. For this class,
Bhattacharya, Ghosh, and Roy~\cite{BhattacharyaGhoshRoy2017} proved
NP-hardness for freely placed point guards and gave a $6$-approximation
measured against the vertex-guard optimum. Ashur, Filtser, and
Katz~\cite{AshurFiltserKatz2021} improved the approximation ratio for
guarding the whole polygon with vertex guards to $2+\varepsilon$ for
every fixed $\varepsilon>0$. Ashur, Filtser, Katz, and
Saban~\cite{AshurFiltserKatzSaban2022} gave a PTAS for guarding the
entire boundary of a weakly visible polygon with vertex guards. Our
hardness result holds on the same class of polygons when guards may
be placed anywhere in the polygon and must cover the entire polygon.

\subsection{Our results}

\begin{theorem}[Main theorem]\label{thm:mainfull}
For every fixed real $\rho\geq1$, it is strongly NP-hard under deterministic polynomial-time reductions to approximate planar Hitting Lines or Point Line Cover within a factor of $\rho$. The hardness holds with integer line coefficients of magnitude $m^{O_\rho(1)}$ for Hitting Lines, and with rational coordinates whose numerators and denominators have magnitude $m^{O_\rho(1)}$ for Point Line Cover, where $m$ is the number of input lines or points, respectively. In both cases the hardness holds under unary encoding of these integers.
\end{theorem}

This settles the constant-factor question for line arrangements and their duals under $\Pclass\ne\NP$. 

\Needspace{7\baselineskip}
\begin{theorem}\label{thm:point-guarding}
For every fixed constant $\rho\geq1$, it is strongly NP-hard under deterministic polynomial-time reductions to approximate Point Guarding in simple polygons within a factor of $\rho$. The result holds even for polygons that are weakly visible from one boundary edge, have link diameter at most two, and have all reflex vertices on one vertical line. The polygons have integer vertex coordinates of magnitude polynomially bounded in the number of vertices.
\end{theorem}


In \autoref{thm:point-guarding}, link diameter at most two means that any two points of the polygon can be joined inside it by a path of at most two straight segments. Section~\ref{sec:point-guarding} proves the theorem by transferring the entire gap from Hitting Lines through an optimum-preserving reduction.

\subsection{Technical overview}

We reduce from $r$-uniform Vertex Cover, where each edge contains $r$ vertices and a cover must meet every edge. Our goal is to make a small vertex cover give a small hitting set and to prove that, in the NO case, even a hitting set that mixes points from many clouds must be large. The construction turns hyperedge membership into point--line incidence. Two features make the gap survive this transformation. The lines for an edge realize many placements of the same pattern, and any point outside the designated marks hits at most two lines.

\paragraph{From vertices to clouds.}
The source hardness result of Guruswami and Lee~\cite{GuruswamiLee2017} separates instances with a vertex cover of size about $n/(r-1)$ from instances in which a cover needs almost all $n$ vertices. We replace each vertex $v$ by a cloud of designated points, called \emph{marks}. Every cloud has the same index grid $B=[M]^{r-1}$, with one mark $m(v,U)$ for each $U\in B$. The same index in different clouds refers to different points. For an edge $e$, we construct a family of lines, each containing exactly one mark from each cloud in $e$ and no other marks. Choosing every mark in the clouds of a vertex cover therefore hits every line. If $N=n|B|$ is the total number of marks, a YES instance has a hitting set of size at most $(1/(r-1)+a)N$, where $a>0$ is a small constant from the source gap.

\paragraph{Which lines do we put in an edge family?}
Give each vertex its own height $h_v$. We represent the other coordinates of a point by the coefficients of a polynomial $F(X)$. A mark at height $h_v$ has polynomial component $(X-h_v)U(X)$, so its polynomial evaluates to zero at $X=h_v$. For each edge $e$, form $P_e(X)=\prod_{v\in e}(X-h_v)$. The line for a translation $Z$ and dilation $j$ is parametrized by height $y$. Its polynomial component $F_y(X)$ has coefficients affine in $y$, which makes its trace a straight line, and satisfies
\[
F_y(y)=j\sigma_e P_e(y),
\]
where $\sigma_e$ is an integer scale for the edge. The right-hand side vanishes exactly at the heights of vertices in $e$. At one of those heights $h_v$, dividing by $X-h_v$ gives the mark index $Z+jT_{e,v}$ for a fixed vector $T_{e,v}$. Thus $Z$ moves the whole pattern of indices and $j$ changes its spacing. We include the line whenever all its indices lie in $B$. Figure~\ref{fig:template-marks} illustrates how these indices choose one mark from each incident cloud.

\paragraph{Why a small selection of marks misses a line.}
Suppose a mark-only hitting set omits at least a $5a$ fraction of the marks. For each index $U$, let $S_U$ be the vertices whose clouds omit the mark at $U$. Averaging over $U$ shows that a constant fraction of indices have $|S_U|\geq 3an$. In a NO instance, every such $S_U$ contains a constant fraction of all source edges. This follows from the near-$n$ vertex-cover lower bound and the bounded source degree. Indeed, selecting all vertices outside $S_U$ and one vertex from each edge inside $S_U$ would give a small cover if there were too few such edges.

Now count the pairs $(U,e)$ with $e\subseteq S_U$. Some single edge $e$ must occur at a constant fraction of the indices. Let $A$ be that set of indices. Each address in $A$ is omitted in every cloud belonging to $e$, as illustrated in Figure~\ref{fig:common-indices}. We still need the omitted addresses to be arranged in the precise pattern of one input line. A consequence of the dense-pattern theorem of Conlon and Gowers~\cite[Theorem~10.3]{ConlonGowers2016} supplies a pair $(Z,j)$ with $Z+jT_{e,v}\in A$ for every $v\in e$, with $j$ bounded independently of the input size. The corresponding line has all its marks omitted. This proves that every mark-only hitting set in the NO case has more than $(1-5a)N$ points.

\paragraph{From designated marks to arbitrary hitting points.}
The evaluation identity also helps control unintended intersections. At an unmarked intersection, $P_e(y)$ is nonzero for every incident line from edge $e$. Two lines in the same family sharing such a point would therefore have the same $j$, and equality of their polynomial components would force the same $Z$. For three different families, the first two scaled polynomials can agree at only finitely many heights. Each of those heights, together with the dilation of the third line, rules out at most one scale for the third family. This lets us choose integer scales that prevent unmarked triple intersections. We also rule out parallel lines. A deterministic search for a projection to the plane preserves the designated incidences and the nonparallelism, and it creates neither new triple intersections nor new incidences at marks.

Consequently, any unmarked point in an unrestricted hitting set can be replaced by at most two marks, one on each line it hits. The NO-case optimum is therefore greater than $(1-5a)N/2$. Comparing this with the YES-case upper bound gives a gap approaching $(r-1)/2$ as $a$ tends to zero. Choosing $r$ large enough makes the gap exceed any prescribed constant $\rho$.

\paragraph{Transferring the gap without loss.}
Point--line duality turns the input lines into points and a hitting point into a line through the corresponding dual points. The construction yields pairwise nonparallel lines, and a shear makes them nonvertical. The distinct slopes then ensure that any vertical line in the dual covers at most one input point and can be replaced by a nonvertical line. Thus the two optima are equal. The integer coefficients of the primal lines remain polynomially bounded after the shear. The dual coordinates are ratios of these integers, so the hardness also holds with unary-encoded numerators and denominators.

For Point Guarding, we use the spike construction of earlier guarding reductions~\cite{BrodenHammarNilsson2001,BhattacharyaGhoshRoy2017}. Place all pairwise intersections inside a rectangle and add a narrow triangular spike for each line along one side, as in Figure~\ref{fig:guarding-spikes}. A hitting point inside the rectangle sees the entire spike of every line it hits. Conversely, a guard inside the rectangle that sees several spike tips must lie close to all their associated lines. The spikes are narrow enough that the determinant of the integer coefficients of any three of those lines has magnitude less than one. It is therefore zero. Since any two lines are nonparallel, their unique intersection also lies on every other line whose tip the guard sees. A guard outside the rectangle sees at most one tip. Thus one hitting point per guard suffices, and the reduction preserves the optimum.

The polygon also has three useful geometric properties. All reflex vertices occur at spike mouths along the same side of the rectangle. Each spike is seen from the point where its line meets the opposite edge, giving weak visibility from that edge. Any two points in different spikes can be joined by two segments through the intersection of their lines, and pairs involving points in the rectangle also need at most two segments. A fine rounding grid preserves these properties and gives polynomially bounded integer coordinates after a common scaling.

\paragraph{Outline of the paper.} Section~2 presents the hypergraph Vertex Cover gap and the dense-pattern lemma used in the reduction. Section~\ref{sec:marks} constructs the designated marks and lines in polynomial coefficient space. Section~\ref{concursec} chooses the edge scales to prevent unmarked triple intersections, and Section~\ref{sec:projection} projects the arrangement onto the plane while preserving the required incidence properties. Section~\ref{sec:alternative} proves Theorem~\ref{thm:mainfull} by establishing the hardness gap for Hitting Lines and transferring it to Point Line Cover via point--line duality. Section~\ref{sec:point-guarding} proves Theorem~\ref{thm:point-guarding} by giving an optimum-preserving reduction from Hitting Lines to Point Guarding.

\section{Preliminaries}
For any positive integer $N$, let $[N]=\{1,\ldots,N\}$.
Let $r\in \mathbb{Z}_+$.
We call a hypergraph $H=(V,E)$ \emph{$r$-uniform} if every hyperedge contains exactly $r$ vertices.
In the \emph{$r$-uniform Vertex Cover} problem, we are given a $r$-uniform hypergraph $H = (V, E)$, where $V$ is a finite set of vertices and $E \subseteq 2^V \setminus \{\emptyset\}$ is a collection of hyperedges, and the goal is to find a subset of vertices $S \subseteq V$ of minimum cardinality such that $S \cap e \neq \emptyset$ for every hyperedge $e \in E$. We refer to this problem simply as Vertex Cover when $r$ is clear from context. We refer to the hyperedges of $H$ simply as edges.

We use the following result of Guruswami and Lee~\cite{GuruswamiLee2017}.

\begin{theorem}[{\cite[Theorem~9]{GuruswamiLee2017}}]\label{LeeVerVChard}
Fix an integer $r\geq3$ and a rational constant $0<a<1/10$. There exists an integer $d=d(r,a)\geq r$, independent of $n$, such that the following problem is NP-hard. Given an unweighted $r$-uniform hypergraph $H=(V,E)$ on $n=|V|\geq r$ vertices in which every vertex belongs to at most $d$ edges, distinguish:
\begin{itemize}\setlength{\itemsep}{1pt}
\item \textbf{YES:} There is a vertex cover $C\subseteq V$ with $|C|\leq\frac{1+a}{r-1}n$.
\item \textbf{NO:} Every vertex cover $C\subseteq V$ has $|C|\geq(1-a)n$.
\end{itemize}
A vertex cover is a subset meeting every edge. In the NO case, there also exist positive constants $\delta,\rho$ depending only on $r,a$ such that every $W\subseteq V$ with $|W|\geq\delta n$ contains at least $\rho|E|$ edges.
\end{theorem}
 
We use the following consequence, which guarantees that in the NO case the subgraph induced by every sufficiently large subset of vertices contains a constant fraction of all edges. 
\begin{theorem}[{Bounded-degree dense vertex cover;
modified version of \cite[Theorem~9]{GuruswamiLee2017}}] \label{vchard}
Fix an integer $r\geq3$ and a rational constant $0<a<1/10$. There exists an integer $d=d(r,a)\geq r$, independent of $n$, such that the following problem is NP-hard. The input is an unweighted $r$-uniform hypergraph $H=(V,E)$ with $n=|V|\geq r$ and a nonempty set $E$ of distinct $r$-element edges. Every vertex belongs to at most $d$ edges. A vertex cover is a set $C\subseteq V$ meeting every edge. Distinguish:
\begin{itemize}\setlength{\itemsep}{1pt}
\item \textbf{YES:} There exists a vertex cover $C$ of size at most $\frac{1+a}{r-1}n\leq(\frac{1}{r-1}+a)n$.
\item \textbf{NO:} Every vertex cover $C$ has $|C|\geq (1-a)n$. Moreover, for every $W\subseteq V$ with $|W|\geq2an$, letting $E(W)=\{e\in E:e\subseteq W\}$, we have
\[
|E(W)|\geq\beta|E|,\qquad \beta=\frac{ra}{d}>0.
\]
\end{itemize}
\end{theorem}


\begin{proof}
We reduce from the problem in \autoref{LeeVerVChard}. 
We may assume $E\neq\varnothing$,
since edgeless instances are trivially YES and can be
replaced by a fixed YES instance with one edge.

Every YES instance in \autoref{LeeVerVChard} is a YES instance
of our problem.  

For the NO case, the vertex-cover size bound is unchanged,
so it remains to show that every NO instance in \autoref{LeeVerVChard} satisfies our additional density guarantee.

Consider any set $W\subseteq V$ with $|W|\geq2an$.
Suppose there are few edges entirely contained
in $W$. We can then construct a small vertex cover
by selecting all vertices in $V\setminus W$ and one
vertex from each remaining uncovered edge.

More precisely, let $E(W)=\{e\in E:e\subseteq W\}$.
Since $V\setminus W$ covers every edge outside
$E(W)$, this gives a vertex cover of size at most
$n-|W|+|E(W)|$. By the NO-case guarantee,
\[
(1-a)n\leq n-|W|+|E(W)|.
\]
It follows that
\[
|E(W)|\geq |W|-an\geq an.
\]

Moreover, since each edge contains exactly $r$
vertices and each vertex belongs to at most $d$
edges, we have
\[
r|E|=\sum_{v\in V}\deg_H(v)\leq dn.
\]
Combining these inequalities yields
\[
|E(W)|\geq an\geq\frac{ra}{d}|E|=\beta|E|.
\]
Thus every NO instance of their problem satisfies
our additional density guarantee and is therefore
a NO instance of our problem.
\end{proof}




We also use the following result of Conlon and Gowers~\cite{ConlonGowers2016}.

\begin{theorem}[{\cite[Theorem~10.3]{ConlonGowers2016}}]\label{structlemma}
Let $q$ be a positive integer, $\delta>0$, and $P\subseteq\mathbb{Z}^q$ be a fixed finite set with at least two elements. There exist a positive integer $N_0$ and a constant $\eta>0$ such that, for every integer $N\geq N_0$, every set $D\subseteq[N]^q$ satisfying $|D|\geq\delta N^q$ contains at least $\eta N^{q+1}$ distinct subsets of the form
\[
u+jP,
\]
where $u\in[N]^q$ and $j$ is a positive integer.
\end{theorem}

In our reduction, we will need the following combinatorial property: given a collection of $r$ integer vectors, any sufficiently dense subset of a sufficiently large integer grid contains a translated and dilated copy of this collection. Importantly, the dilation parameter must be bounded independently of the given vectors and the size of the grid. We obtain this property by applying the above theorem to a fixed auxiliary pattern in $\mathbb{Z}^r$.

\begin{theorem}[{Dense patterns with bounded dilation;
modified version of \cite[Theorem~10.3]{ConlonGowers2016}}]
\label{thm:dense_patterns}
Fix an integer $ r\geq2 $ and a constant $0<\alpha<1$. There exist a positive integer $K$, 
depending only on $r,\alpha$, with the following property.

Let $T,M$ be positive integers satisfying
\[
M\geq \frac{2(r-1)KT}{\alpha},
\]
and let $t_1,\ldots,t_r\in\mathbb{Z}^{r-1}$ be vectors satisfying $\|t_i\|_\infty\leq T$ for every $i\in[r]$.

Then, for every subset $A\subseteq[M]^{r-1}$ with $|A|\geq\alpha M^{r-1}$, there exists a pair 
$(z,j)\in\mathbb{Z}^{r-1}\times[K]$ such that
\[
z+jt_i\in A
\qquad\text{for every }i\in[r].
\]
\end{theorem}

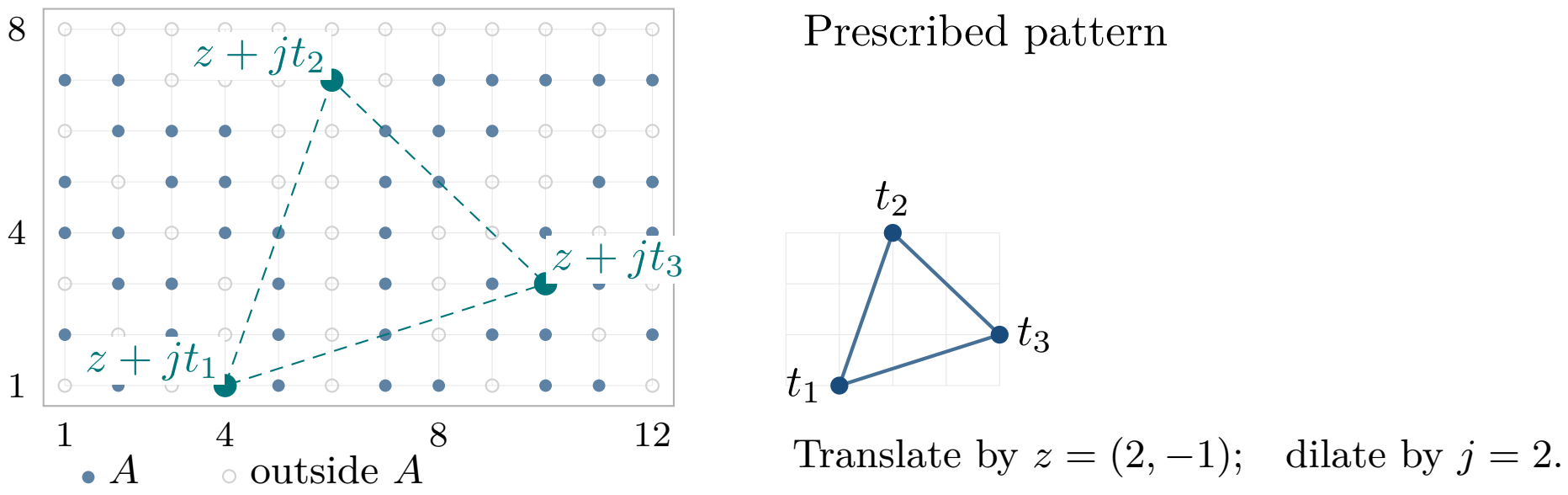
\begin{figure}[!htbp]
\centering
\input{figures/dense_pattern.tex}
\caption{A dense subset $A$ of an integer grid contains a translated and dilated copy of the prescribed pattern. In the illustrated example, $r=3$, $t_1=(1,1)$, $t_2=(2,4)$, $t_3=(4,2)$, $z=(2,-1)$, and $j=2$. The three highlighted points belong to $A$.}
\label{fig:dense-pattern}
\end{figure}

Figure~\ref{fig:dense-pattern} illustrates the pattern guaranteed by the theorem.

There are two main differences between the above theorem and Theorem~10.3 of \cite{ConlonGowers2016}.
First, the constants in their theorem may depend on the pattern $P$, whereas in our theorem the constants must be independent of the template vectors $t_1,\ldots,t_r$, since these vectors depend on the input hypergraph. 
Second, although the dilation parameter $j$ in their theorem is implicitly bounded by the size of the grid, we require the stronger bound $j\leq K$, where $K$ is independent of both the grid size $M$ and the template vectors.

To overcome these difficulties, instead of searching directly for the desired pattern in $A$, we search for a fixed auxiliary pattern in the preimage of $A$ under a suitable mapping.

\begin{proof}[Proof of Theorem~\ref{thm:dense_patterns}]
Suppose that $A \subseteq [M]^{r-1}$ satisfies $|A|\geq\alpha M^{r-1}$, and that $t_1,\ldots,t_r\in\mathbb{Z}^{r-1}$ satisfy $\|t_i\|_\infty\leq T$ for every $i\in[r]$.

For every \emph{translation vector} $x\in\mathbb{Z}^{r-1}$, define the mapping $\sigma_x:\mathbb{Z}^r\rightarrow\mathbb{Z}^{r-1}$ by
\[
\sigma_x(u)=x+\sum_{i=1}^r u_it_i.
\]

Let
\[
P=\{0,b_1,\ldots,b_r\}\subseteq\mathbb{Z}^r,
\]
where $b_1,\ldots,b_r$ are the standard basis vectors of $\mathbb{R}^r$. Our goal is to find a translated and dilated copy of this fixed pattern in the preimage of $A$ under $\sigma_x$.

Indeed, suppose that for some $u\in\mathbb{Z}^r$ and positive integer $j$, we have
\[
\sigma_x(u+jb_i)\in A
\qquad\text{for every }i\in[r].
\]
Setting
\[
z=\sigma_x(u)=x+\sum_{i=1}^r u_it_i,
\]
we obtain
\[
\sigma_x(u+jb_i)=z+jt_i\in A
\qquad\text{for every }i\in[r].
\]
Thus, finding a copy of the fixed auxiliary pattern in the preimage gives us a copy of the desired template in $A$.

We now restrict our attention to the auxiliary grid $[N]^r$, where $N$ will be defined below. For every $x\in\mathbb{Z}^{r-1}$, define
\[
D_x=\{u\in[N]^r:\sigma_x(u)\in A\}.
\]

Although $A$ is dense in $[M]^{r-1}$, the set $D_x$ need not be dense for every translation vector $x$, since some translations may map most or all of the auxiliary grid outside $A$. To apply Theorem~10.3 of \cite{ConlonGowers2016}, we therefore need to find a translation vector $x$ for which $D_x$ is sufficiently dense. We accomplish this by averaging over a suitable set of translation vectors.

Set
\[
C=\left(1+\frac{r}{r-1}\right)^{r-1}
\qquad\text{and}\qquad
\delta=\frac{\alpha}{2C}.
\]

Let $N_0$ and $\eta$ be the constants given by \autoref{structlemma}  for the fixed pattern $P$ and density $\delta$. Choose an integer $K\geq\max\{2,N_0\}$ and set $N=K$.

Consider the set of translation vectors
\[
X_0=[1-rNT,M+rNT]^{r-1}\cap\mathbb{Z}^{r-1}.
\]

For every $u\in[N]^r$ and every $a\in A$, there exists a unique translation vector
\[
x=a-\sum_{i=1}^r u_it_i
\]
such that $\sigma_x(u)=a$, and hence $u\in D_x$.

Since $\|t_i\|_\infty\leq T$ and $u_i\leq N$ for every $i\in[r]$, this translation vector belongs to $X_0$. Consequently, counting the pairs $(x,u)$ such that $u\in D_x$ gives
\[
\sum_{x\in X_0}|D_x|
=|A|N^r
\geq\alpha M^{r-1}N^r.
\]

Moreover, since
\[
M\geq\frac{2(r-1)KT}{\alpha}
=\frac{2(r-1)NT}{\alpha},
\]
we have
\[
|X_0|=(M+2rNT)^{r-1}
\leq
\left(1+\frac{r\alpha}{r-1}\right)^{r-1}M^{r-1}
\leq CM^{r-1}.
\]

Call a translation vector $x$ good if $|D_x|\geq\delta N^r$. The translation vectors that are not good contribute at most
\[
\delta|X_0|N^r
\leq\frac{\alpha}{2}M^{r-1}N^r
\]
to the above sum. Since each good translation vector contributes at most $N^r$, there are at least
\[
\frac{\alpha}{2}M^{r-1}
\]
good translation vectors.

By \autoref{structlemma}, for every good translation vector $x$, the set $D_x$ contains at least $\eta N^{r+1}$ distinct subsets of the form $u+jP$.

As shown above, each such subset gives a pair $(z,j)$, where $z=\sigma_x(u)$, satisfying
\[
z+jt_i\in A
\qquad\text{for every }i\in[r].
\]





Since $u+jP\subseteq[N]^r$ and $P$ contains both $0$ and the standard basis vectors, we have $1\leq j<N=K$. Thus $(z,j)$ is the required pair.
\end{proof}

Let $H=(V,E)$ be an instance of the Vertex Cover problem
in \autoref{vchard}, with $n=|V|$. Our reduction represents
each vertex $v\in V$ by a collection of designated points
(marks), which we call the \emph{cloud} of $v$.

\section{Marks and polynomial coefficient space}
\label{sec:marks}
We  define the following parameters.
$ \alpha=a\beta $, where $a $ and $\beta$ are as in \autoref{vchard}.
Choose $K$ from  \autoref{thm:dense_patterns}.
Define $M=\left\lceil\frac{2(r-1)KT}{a\beta}\right\rceil $ and
$ T=(1+r|E|^2K^3+|E|K^2)(n+1)^{r-1}. $
For now, we can think of $M$, $K$, and $T$ as large positive integers. The reasons for their precise definitions will become clear in the analysis.

Henceforth for any $ \Tilde{r} \in \mathbb{Z}_+$  we associate the point $ U= (U_0,U_1, \ldots  U_{\Tilde{r}})  \in \mathbb{R}^{ \Tilde{r} +1  } $ with the polynomial $U(X)= \sum_{i=0}^{\Tilde{r}} U_i X^i $.
That is we will think of $U(X)$ as the point $ U= (U_0,U_1, \ldots  U_{\Tilde{r}})$ and vice versa.

Assign each vertex $v$ of the hypergraph a distinct integer height $h_v\in[n]$.
The \emph{height} is the first geometric coordinate of every mark in the vertex $v$'s cloud.

Let $B=[M]^{r-1}$. A mark is indexed by a pair $(v,U)$, with $v\in V$ and $U=(u_0,\ldots,u_{r-2})\in B$. 
Each cloud uses the same $M^{r-1}$ indices; the total number of marks is $ nM^{r-1}$. 
Interpret the index as a polynomial $U(X)=\sum_{i=0}^{r-2}u_iX^i$.

\begin{figure}[!htbp]
\centering
\input{figures/vertex_clouds.tex}
\caption{Each vertex $v$ is represented by a cloud of $M^{r-1}$ marks at height $h_v$. All clouds use the same index set $B$. The clouds are shown schematically; the actual marks lie in $\mathbb{R}^{r+1}$.}
\label{fig:vertex-clouds}
\end{figure}
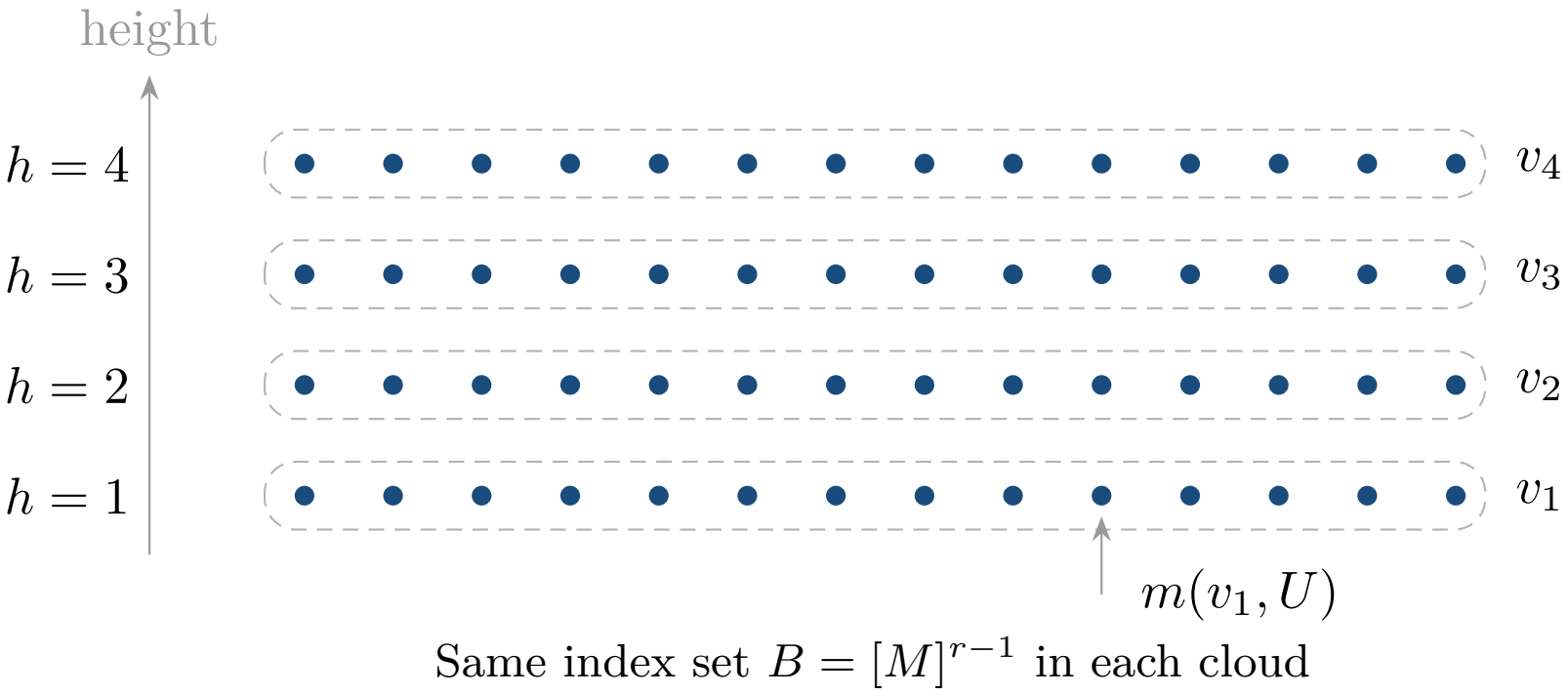

Our goal is to construct lines that pass through certain choices of marks corresponding to the vertices of an edge, without passing through marks corresponding to other vertices. 
To achieve this, we construct the marks such that the ``polynomial component'' of each mark vanishes when evaluated at its height. 
Define the mark
\[
\boxed{m(v,U)=(h_v,(X-h_v)U(X)).}
\]
We call $(X-h_v)U(X)$ the \emph{polynomial component} of the mark and, more generally, $F(X)$ the polynomial component of any point $(y,F(X))$.
Figure~\ref{fig:vertex-clouds} illustrates the organization of the marks into clouds.

\noindent\textbf{(P1)} All marks are distinct. Marks corresponding to different vertices have distinct heights. For two marks corresponding to the same vertex $v$, equality of their polynomial components implies $ (X-h_v)U(X)=(X-h_v)U'(X) $, and hence $U=U' $.

\subsection{Constructing lines for the edges}
For each edge $e$,  define the polynomial
\[ P_e(X)=\prod_{v\in e}(X-h_v). \]
The polynomial $P_e(X)$ is monic\footnote{A polynomial is \emph{monic} if the coefficient of its highest-degree term is $1$.} of degree $r$ and $P_e(h_v)=0$ exactly when $v\in e$. Thus its roots encode membership in the edge.
For each edge $e$, let $\sigma_e\in[1+r|E|^2K^3+|E|K^2]$
be a positive integer scale whose value we determine in
Section~\ref{concursec} to prevent unwanted intersections of the lines we define.


For the marks chosen for an edge to lie on a common line, their polynomial components should depend affinely on their heights. We will achieve this by choosing their indices using template vectors. For edge $e$, and vertex $v \in e$, define the template vector
\[ \boxed{T_{e,v}(X)=\sigma_e\left(\frac{P_e(X)}{X-h_v}-X^{r-1}\right),\quad v\in e.} \]
Since $v\in e$, the quotient is a monic polynomial of degree $r-1$. Subtracting $X^{r-1}$ cancels the leading term, leaving an integer coefficient vector of dimension $r-1$, the dimension of the index space.

Since every vertex height is at most $n$, the absolute
value of each coefficient of $P_e(X)/(X-h_v)$ is at most $(n+1)^{r-1}$. By our upper bound on $\sigma_e$, we have $\|T_{e,v}\|_\infty\leq T$.

For a polynomial $Z$ of degree at most $r-2$ and $j\in[K]$, define
\[
U_{v,Z,j}  =  Z  +jT_{e,v}.
\]
When $Z$ and $j$ are known, we use $U_v :=  U_{v,Z,j} $.
We first show that the template vectors ensure the desired collinearity.

\begin{lemma}
For any edge $e$, polynomial $Z$ of degree at most $r-2$,
and integer $j \in [K] $, the points $(h_v,(X-h_v)U_{v,Z,j}(X))$, for $v\in e$, are collinear.
\end{lemma}
\begin{proof}   


Since
$ U_v(X)=Z(X)+jT_{e,v}(X), $ 
the polynomial component  $(X-h_v)U_v(X) $ of the point $(h_v,(X-h_v)U_{v,Z,j}(X))$ is 
\[
(X-h_v)\big(Z(X)+jT_{e,v}(X)\big).
\]
Substituting the definition of $T_{e,v}$, we obtain
\[
\begin{aligned}
&(X-h_v)\big(Z(X)+jT_{e,v}(X)\big)   
={}&  (X-h_v)Z(X)
+j\sigma_e(X-h_v)\left(\frac{P_e(X)}{X-h_v}-X^{r-1}\right)  \\
={}&(X-h_v)Z(X)  
+j\sigma_e\left(P_e(X)-(X-h_v)X^{r-1}\right)
\end{aligned}
\]
Expanding and regrouping the right-hand side gives
\[
\begin{aligned}
&XZ(X)-h_vZ(X)+j\sigma_e P_e(X)-j\sigma_e X^r+j\sigma_e h_vX^{r-1}\\
&\qquad= XZ(X)+j\sigma_e\big(P_e(X)-X^r\big)
+ h_v\big(j\sigma_e X^{r-1}-Z(X)\big).
\end{aligned}
\]

Define the polynomial
\[
F_y(X)=XZ(X)+j\sigma_e\big(P_e(X)-X^r\big)
+y\big(j\sigma_e X^{r-1}-Z(X)\big).
\]
The preceding identity shows that $(h_v,(X-h_v)U_v(X))=(h_v,F_{h_v}(X))$. Since $F_y(X)$ is affine in $y$, all these points lie on the line
\[
\ell_{e,Z,j}=\{(y,F_y(X)):y\in\mathbb{R}\}.
\]
\end{proof}

We write $\ell_e$ for $\ell_{e,Z,j}$ when $Z$ and $j$ are understood.
Note that for each $y \in \mathbb{R}$, the line contains only one point with height $y$.  
Thus, for each $v\in e$, the line contains at most
one mark corresponding to $v$.
It contains a mark corresponding to $v$ if and only if $U_{v,Z,j}=Z+jT_{e,v}\in B$.
We retain only the lines $\ell_{e,Z,j}$ for which $U_{v,Z,j}\in B$ for every $v\in e$.
We next show that these lines do not contain marks associated with vertices outside the corresponding edge.

\begin{lemma}
For any constructed line $\ell_{e,Z,j}$ and any vertex
$w\in V\setminus e$, no mark corresponding to $w$
lies on $\ell_{e,Z,j}$.
\end{lemma}
\begin{proof}
    Note that for each mark  $ m(w,U) = (h_w,(X-h_w)U(X)) $ of $w$, the polynomial component $  (X-h_w)U(X)  $ evaluates to 0 at $X=h_w$.
Also the height of each mark $m(w,U)$ is $h_w$.

    We show that  the point $ ( h_w ,  F_{ h_w }(X) ) $ on the line $\ell_e$ of height $h_w$ has the property that the polynomial component  $ F_{ h_w }(X)  $   satisfies  $ F_{ h_w }(h_w) \neq 0 $.
    Note from the definition of $P_e(X)$ and the fact that $w \notin e$, $P_e(h_w) \neq 0$.
   $ F_{ h_w }(h_w) =    h_w Z( h_w)+j \sigma_e \big( P_e( h_w) -  h_w^r \big)  + h_w ( j\sigma_e  h_w^{r-1}-Z( h_w) )  =  j\sigma_e(P_e( h_w)- h_w^r+ h_w\, h_w^{r-1})  =  j\sigma_e(P_e( h_w) ) \neq 0  $.

   The last inequality comes from the fact that $ j, \sigma_e, P_e(h_w) $ are all nonzero.

   Since the $F_{ h_w }(h_w) \neq 0 $,   $ ( h_w ,  F_{ h_w }(X) ) $   is not a mark for $w$.
\end{proof}

The particular formula 
$T_{e,v}(X)=\sigma_e\left(\frac{P_e(X)}{X-h_v}-X^{r-1}\right) $  simultaneously achieves the following for an edge $e$.

\noindent\textbf{(P2) Collinearity:} For each retained line, the marks $\{m(v,U_{v,Z,j}):v\in e\}$ are collinear.

\noindent\textbf{(P3) Exact incidences:} The roots of $P_e(X)$ ensure that the line contains marks only from the intended vertex clouds.

\begin{figure}[!htbp]
\centering
\input{figures/template_marks.tex}
\caption{From index space to geometric space for $e=\{v_1,v_2,v_4\}$ with heights $1,2,4$. For $\sigma_e=j=1$ and $Z=(3,8)$ (constant coefficient first), the template gives $U_{v_1}=(11,2)$, $U_{v_2}=(7,3)$, and $U_{v_4}=(5,5)$. These indices need not be collinear, but their corresponding marks are collinear. The line misses all marks of the cloud at height $3$. The geometric space is represented schematically.}
\label{fig:template-marks}
\end{figure}
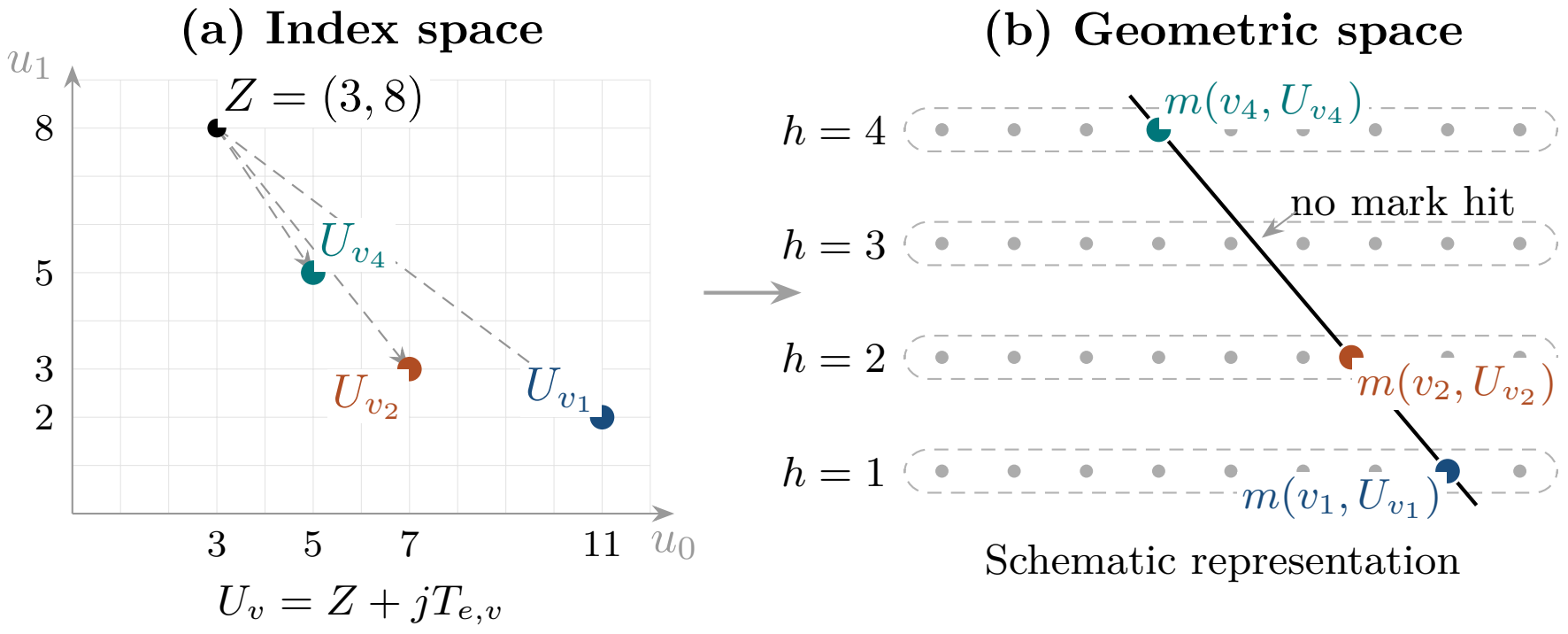

Figure~\ref{fig:template-marks} illustrates both properties for an edge of size three.

We also wish to achieve that no three of these lines meet at a point that is not a mark.

We designate the set of all marks as $\mathcal P$.

\paragraph{Constructing lines for the Hitting Lines problem.}
The set of lines is defined as follows.
For each edge $e\in E$, each $j\in[K]$, and each $Z\in\mathbb{Z}^{r-1}$ satisfying $Z+jT_{e,v}\in B$ for every $v\in e$, we include the line $\ell_{e,Z,j}$ in the construction. Each such line contains exactly $r$ designated marks.

We show this instance has polynomial size.
Since $j\leq K$ and $\|T_{e,v}\|_\infty\leq T$,
each coordinate of $Z$ lies between $1-KT$ and $M+KT$.
Thus the construction contains at most
$|E|K(M+2KT)^{r-1}$ lines and exactly $nM^{r-1}$ marks.

\paragraph{Polynomial-size construction.} Since $r$ and $K$ are constants and both $M$ and $T$
are polynomially bounded in $n$, the instance has
polynomial size and can be constructed in polynomial time.

\section{Avoiding unmarked triple intersections}\label{concursec}

We choose the scales $\sigma_e$ to ensure that each unmarked point hits at most two lines and can therefore be replaced by at most two marks. Consequently, any hitting set containing unmarked points can be converted into a hitting set that uses only marks and has at most twice as many points.

\paragraph{Step 1: Two lines from the same edge cannot meet at an unmarked point}
Recall that each line is identified by a triple $(e,Z,j)$. Recall its polynomial component at height $y$ is

$ F_{y,Z,j}(X)={} (X-y)Z(X) 
 +j\sigma_e(P_e(X)-X^r+yX^{r-1}). $

 Suppose for $( Z, j ) \neq (Z', j' ) $, we have an intersection of the lines $  \ell_{e,Z,j} $ and $  \ell_{e,Z',j'} $ at an unmarked point.  
 Suppose that the lines intersect at height $y$. 
 Since every retained line for $e$ contains a mark at height $h_v$ for each $v\in e$, an intersection at an unmarked point must have $y\neq h_v$ for every $v\in e$.
 So $ P_e(y)  \neq  0 $.
 Then we have
$ F_{y,Z,j}(X)  =  F_{y,Z',j'}(X) $.
So 
\begin{equation}\label{concursameedge}    
  (X-y)Z(X) 
 +j\sigma_e(P_e(X)-X^r+yX^{r-1})  = (X-y)Z'(X) 
 +j'\sigma_e( P_e(X)-X^r+yX^{r-1} ).  \end{equation}

 Substituting $X=y$,   it follows that  $  j \sigma_e( P_e(y) ) =  j' \sigma_e( P_e(y) )    $.  
 Since  $ P_e(y)  \neq  0 $,  $j=j'$.
 Substituting $j=j' $ \eqref{concursameedge} yields $(X-y)Z(X)=(X-y)Z'(X)$ and hence $Z=Z'$.

\paragraph{Step 2: Prevent triple intersections involving different edges}
From the previous paragraph, if three lines meet at a finite unmarked point, they must belong to three distinct edges.
The previous results apply for all choices of $\sigma_e$.
Next we show how to choose $\sigma_e$  to avoid concurrencies at non-marked points.
Note for any edge $e$, any point $(y,F)$ on a line $  \ell_{e,Z,j } $, satisfies  $F(y)  =j\sigma_eP_e(y)$.
Importantly, evaluating the polynomial component at the height $y$ eliminates the dependence on the translation vector $Z$. Thus, to prevent finite unmarked triple intersections, we need only consider the edges and their dilation parameters, rather than every possible choice of translation.

Suppose these edges are $e,f,g$, and their respective dilation parameters are $i,j,k\in[K]$. If all three lines pass through the same unmarked point $(y,F)$, then
\[
\begin{aligned}
F(y)&=i\sigma_eP_e(y),\\
F(y)&=j\sigma_fP_f(y),\\
F(y)&=k\sigma_gP_g(y).
\end{aligned}
\]
Note that if $(y,F)$  is not a mark then $ F(y) \neq 0 $.
Indeed, if $F(y)=0$, then $ i\sigma_e P_e(y)=0$, which implies that $y=h_v$ for some $v\in e$. However, by construction, the unique point on this line at height $h_v$ is the mark $m(v,Z+iT_{e,v})$, which is a contradiction.

Therefore, a necessary condition for such a triple intersection is
\begin{equation}
i\sigma_eP_e(y)=j\sigma_fP_f(y)
=k\sigma_gP_g(y)\neq 0.
\tag{F}\label{eq:forbidden-finite}
\end{equation}

We will choose the scales so that \eqref{eq:forbidden-finite} never occurs for three distinct edges and any $i,j,k\in[K]$. Before choosing the scales, we identify a second restriction that prevents parallel lines.

\subsection{Preventing parallel lines}
\label{sec:original-parallelism}

We also require that no two constructed lines be parallel. This property simplifies the proof that projection introduces no new triple intersections in Section~\ref{sec:projection-triples} and allows us to obtain a planar arrangement of pairwise nonparallel lines, as needed for the duality reduction to Point Line Cover.

For our constructed line $(e,Z,j)$, recall from Section \ref{sec:marks} that
\[
\ell_{e,Z,j}(y)=(y,A(X)+yD(X)),\qquad
\begin{aligned}
A(X)&=XZ(X)+j\sigma_e(P_e(X)-X^r),\\
D(X)&=j\sigma_e X^{r-1}-Z(X).
\end{aligned}
\]
Its direction vector is
\[
\boxed{(1,\,-Z+j\sigma_e X^{r-1})}.
\]
Because the first coordinate of every direction vector is one, two such vectors are parallel if and only if they are equal. We choose the scales so that distinct triples $(e,Z,j)$ give nonparallel direction vectors.

\textbf{Case 1: Lines from the same edge.} Suppose the triples $(e,Z,i)$ and $(e,Z',j)$ have parallel direction vectors. Since the height component is already normalized to one, their polynomial direction coordinates must agree:
\[
-Z+i\sigma_e X^{r-1}=-Z'+j\sigma_e X^{r-1}.
\]
The polynomials $Z$ and $Z'$ have degree at most $r-2$. Comparing the coefficient of $X^{r-1}$ yields $i\sigma_e=j\sigma_e$, so $i=j$. Comparing the remaining coefficients gives $Z=Z'$. The triples are identical, not two distinct lines.

\textbf{Case 2: Lines from different edges.} For triples $(e,Z,i)$ and $(f,Z',j)$, equality of directions would similarly imply the following forbidden equality:
\begin{equation}
\boxed{i\sigma_e=j\sigma_f.}
\tag{P}\label{eq:forbidden-parallel}
\end{equation}
We choose the scales so that condition \eqref{eq:forbidden-parallel} never occurs for any distinct edges $e,f$ and any $i,j\in[K]$. Equivalently, we require
\[
\boxed{\{i\sigma_e:i\in[K]\}\cap\{j\sigma_f:j\in[K]\}=\varnothing
\quad(e\ne f).}
\]
If this condition is satisfied, no two distinct original lines are parallel. This also establishes that distinct triples $(e,Z,j)$ define distinct lines, since coincident lines would have the same direction.

\subsection{Choosing the scales}
We now define $\sigma_e$ for all edges $e$. We process the edges one at a time in an arbitrary order. Suppose that scales have already been chosen for edges $e_1,\ldots,e_t$ so that both of the conditions derived above hold:
\begin{itemize}
\item Avoiding \eqref{eq:forbidden-finite}: No three scaled polynomial values coincide at a nonzero value for three distinct previously processed edges.
\item Avoiding \eqref{eq:forbidden-parallel}: No two scaled indices coincide for distinct previously processed edges.
\end{itemize}
Let $g=e_{t+1}$ be the next edge. We must choose $\sigma_g$ so that both properties continue to hold after adding $g$. Initially, when no edges have been processed, both conditions hold vacuously.

\textbf{Avoiding \eqref{eq:forbidden-finite}: finite triple intersections.} Fix any two distinct edges $e,f\in\{e_1,\ldots,e_t\}$ and any $i,j\in[K]$. Consider the equation
\[
i\sigma_eP_e(y)=j\sigma_fP_f(y).
\]
Equivalently, we need a root of the polynomial
\[
D(Y)=i\sigma_eP_e(Y)-j\sigma_fP_f(Y).
\]
This is a nonzero polynomial of degree at most $r$: if it were identically zero, comparing the leading coefficients of the monic polynomials would imply $i\sigma_e=j\sigma_f$ and then $P_e=P_f$, contrary to $e\ne f$. Therefore $D$ has at most $r$ complex roots.

At each such root $y_0$ with a nonzero common value, and for each $k\in[K]$, we must avoid choosing
\[
\boxed{\sigma_g=\frac{i\sigma_eP_e(y_0)}{kP_g(y_0)}}
\]
when $P_g(y_0)\ne0$. If $P_g(y_0)=0$ it cannot match that nonzero value. Each root therefore rules out at most one positive integer scale for a fixed $k$. Roots with common value zero do not impose a restriction.

\textbf{Avoiding \eqref{eq:forbidden-parallel}: parallel lines.} When choosing $\sigma_g$, for every earlier edge $e$ and $i,k\in[K]$, we forbid the value $\sigma_g=i\sigma_e/k$ if it is a positive integer. Each pair of indices excludes at most one value, so this contributes at most $|E|K^2$ forbidden scales, in addition to those forbidden by finite triple intersections.

\textbf{Testing a candidate exactly.} The counting argument below shows that a valid scale exists, but we also need to find one deterministically in polynomial time. We could compute the roots $y_0$ of $D(Y)$ and check whether a candidate $s$ for $\sigma_g$ gives $i\sigma_eP_e(y_0)=ksP_g(y_0)$. However, these roots may be irrational, and numerical approximations cannot reliably determine whether the equality holds exactly.

Instead, define
\[
H(Y)=i\sigma_eP_e(Y)-ksP_g(Y).
\]
We want to check whether $D$ and $H$ have a common root with nonzero common polynomial value. Two polynomials have a common complex root if and only if their greatest common divisor has positive degree.

First remove from $D$ all factors $Y-h_v$ (with their full multiplicities) for $v\in e\cap f$, obtaining $D_0$. These are precisely the roots at which $P_e$ and $P_f$ both vanish. We need not exclude these roots since intersections at designated marks are allowed.

Reject the candidate $s$ if
\[
\boxed{\deg\gcd(D_0(Y),H(Y))>0.}
\]
Repeat this test for each relevant pair of previously processed edges and every $i,j,k\in[K]$. Computing the polynomial gcd over the rationals uses exact arithmetic and can be done in polynomial time. There is no need to compute or approximate any roots. This gives a deterministic polynomial-time test for the restrictions arising from finite triple intersections. For parallel lines, reject $s$ if $ks=i\sigma_e$ for any earlier edge $e$ and $i,k\in[K]$. Accept a candidate only if it avoids both \eqref{eq:forbidden-finite} and \eqref{eq:forbidden-parallel}.

\subsection{Existence of suitable scales}
Recall that we have already chosen the scales of $e_1,\ldots,e_t$ and now need to choose $\sigma_g$ for $g=e_{t+1}$. The previously chosen scales avoid both forbidden conditions. Thus we need to avoid only new occurrences involving $g$.

\textbf{Condition \eqref{eq:forbidden-finite}: finite triple intersections.} We must avoid the equality
\[
i\sigma_eP_e(y)=j\sigma_fP_f(y)=k\sigma_gP_g(y)\ne0
\]
for all distinct previously processed edges $e,f$, all $i,j,k\in[K]$, and all heights $y$.

For fixed $e,f,i,j$, the polynomial $D(Y)=i\sigma_eP_e(Y)-j\sigma_fP_f(Y)$ is nonzero and has degree at most $r$. Hence there are at most $r$ candidate roots $y_0$ (even counting complex roots). For each root with a nonzero common value and each $k$, the only possible forbidden scale is
\[
\sigma_g=\frac{i\sigma_eP_e(y_0)}{kP_g(y_0)},
\]
provided $P_g(y_0)\ne0$. If $P_g(y_0)=0$, no scale can produce the required nonzero equality. Thus each root and each $k$ forbid at most one positive integer scale. There are at most $|E|^2$ choices of the pair $e,f$ and $K^3$ choices of the indices $i,j,k$. Therefore, condition \eqref{eq:forbidden-finite} forbids at most
\[
r|E|^2K^3
\]
positive integer scales.

\textbf{Condition \eqref{eq:forbidden-parallel}: parallel lines.} We must avoid the equality
\[
i\sigma_e=k\sigma_g
\]
for every previously processed edge $e$ and all $i,k\in[K]$.

For fixed $e,i,k$, the only possible forbidden scale is $\sigma_g=i\sigma_e/k$. There are at most $|E|$ choices of $e$ and $K^2$ choices of $i,k$. Therefore, condition \eqref{eq:forbidden-parallel} forbids at most
\[
|E|K^2
\]
positive integer scales.

\textbf{Combining the two restrictions.} Together, the two conditions forbid at most $r|E|^2K^3+|E|K^2$ distinct positive integers. The following range contains one more integer than this bound:
\[
\boxed{1\le\sigma_g\le1+r|E|^2K^3+|E|K^2.}
\]
Therefore, at least one integer in this range is not forbidden by either condition. We choose such a value for $\sigma_g$.

By repeating this step, we obtain scales avoiding both conditions for all edges. Since the range is polynomially bounded, we can find a valid scale deterministically in polynomial time using the exact tests for \eqref{eq:forbidden-finite} and \eqref{eq:forbidden-parallel} described above. The resulting arrangement satisfies two further properties.

\noindent\textbf{(P4)} Every unmarked point lies on at most two constructed lines.

\noindent\textbf{(P5)} No two distinct constructed lines are parallel.





\section{Projection onto the plane}
\label{sec:projection}

We project the lines and marks constructed in
$\mathbb{R}^{r+1}$ onto $\mathbb{R}^2$ using a linear map
that preserves the geometric properties (P1)--(P5) established
in Sections~\ref{sec:marks} and~\ref{concursec}. The following lemma
states the corresponding properties of the projected arrangement.
\begin{lemma}\label{lem:projection}
Given the marks and lines constructed in the previous
sections, we can find in deterministic polynomial time
a linear map $\Phi:\mathbb{R}^{r+1}\to\mathbb{R}^2$
such that:
\begin{itemize}
    \item[\textbf{(P1$'$)}] Distinct marks have distinct images.
    \item[\textbf{(P2$'$)}] The image of each line is a line, and
    distinct lines have distinct images.
    \item[\textbf{(P3$'$)}] For every mark $m$ and constructed line
    $\ell$, we have $\Phi(m)\in\Phi(\ell)$ if and
    only if $m\in\ell$.
    \item[\textbf{(P4$'$)}] Every point that is not a projected mark
    lies on at most two projected lines.
    \item[\textbf{(P5$'$)}] No two projected lines are parallel.
\end{itemize}
\end{lemma}
\subsection{The projection and its basic constraints}
\begin{proof}
We choose two integer vectors $\mathbf a=(a_0,\ldots,a_r)$ and $\mathbf b=(b_0,\ldots,b_r)$ and use the linear map
\[
\boxed{\Phi(p)=(\mathbf a^\top p,\mathbf b^\top p).}
\]
Recall that the original mark is $m(v,U)=(h_v,(X-h_v)U(X))$. Writing $(X-h_v)U(X)=\sum_{i=0}^{r-1}c_iX^i$, its two-dimensional image is
\[
\boxed{\Phi(m(v,U))=
\begin{pmatrix}
a_0h_v+\sum_{i=0}^{r-1}a_{i+1}c_i\\
b_0h_v+\sum_{i=0}^{r-1}b_{i+1}c_i
\end{pmatrix}.}
\]
The same vectors $\mathbf a,\mathbf b$ are used for every mark and line. Since the original marks have integer coordinates, so do their images.

Write a constructed line as $\ell=\{p+yd:y\in\mathbb R\}$, where $p$ is a point on the line and $d$ is its nonzero direction vector. Its image is
\[
\Phi(\ell)=\{\Phi(p)+y\Phi(d):y\in\mathbb R\}.
\]
As long as $\Phi(d)\ne0$, the image is a line. Every mark on the original line therefore maps onto the projected line.

Projection must not introduce unwanted mark--line incidences or new triple intersections. New pairwise intersections, however, are allowed (Figure~\ref{fig:projection-intersections}).

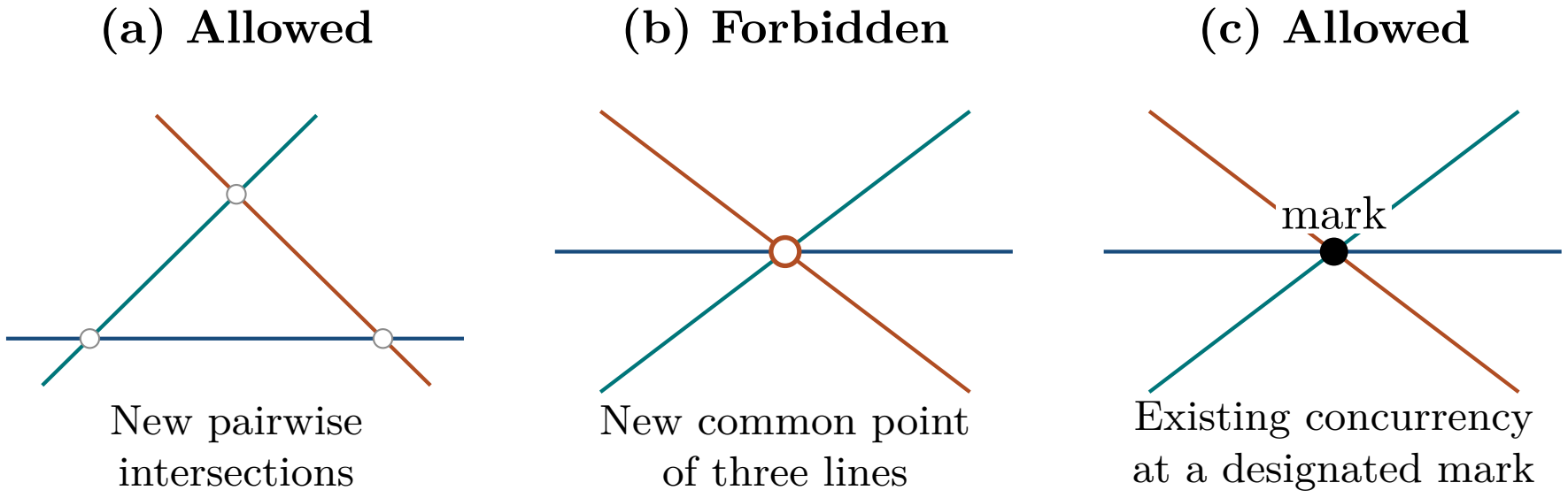
\begin{figure}[!htbp]
\centering
\input{figures/projection_intersections.tex}
\caption{Possible configurations after projection. New pairwise intersections are permitted, but a new common intersection of three distinct lines is forbidden. Existing concurrency at a designated mark is preserved. Open circles denote unmarked intersections and the filled circle denotes a designated mark.}
\label{fig:projection-intersections}
\end{figure}

Each requirement is a polynomial constraint $f(\mathbf a,\mathbf b)\ne0$. To show its polynomial is nonzero, we need only exhibit a real choice satisfying that constraint alone. These choices may differ; we find a single integer choice satisfying all constraints at the end.

\paragraph{Distinct marks.}
For every pair of distinct marks $p,q$, require
\[
\mathbf a^\top(p-q)\ne0.
\]
This separates their first coordinates. Since $p-q\ne0$, the polynomial is not identically zero: take $\mathbf a=p-q$. Moreover, by (P2), every constructed line contains at least two distinct marks. Keeping these marks distinct ensures that the line does not collapse (i.e., map to a single point).

\paragraph{Nonparallel lines.}
Hitting Lines allows parallel lines; we exclude them for the final duality reduction to Point Line Cover. For distinct lines with directions $d_1,d_2$, require
\[
\det\big(\Phi(d_1),\Phi(d_2)\big)\ne0.
\]
The projected lines are then nonparallel and distinct. By (P5), $d_1,d_2$ are independent. Sending them to the standard basis of $\mathbb R^2$ makes the determinant one.

\paragraph{No unwanted mark--line incidences.}
For each mark $q$ not on a constructed line $\ell=\{p+yd:y\in\mathbb R\}$, require
\[
\det\big(\Phi(q-p),\Phi(d)\big)\ne0.
\]
This ensures that $\Phi(q)-\Phi(p)$ is not parallel to $\Phi(d)$, so $\Phi(q)$ does not lie on the projected line. Since $q$ does not lie on the original line, $q-p$ and $d$ are independent. As in the previous paragraph, we can send these vectors to the two standard basis vectors, so the determinant is not identically zero.

\subsection{Preventing new triple intersections}
\label{sec:projection-triples}

Consider three constructed lines $\ell_i=\{p_i+yd_i:y\in\mathbb R\}$, $i\in[3]$, that do not share a common point. Recall from (P5) that no two constructed lines are parallel before projection. We use this property to show that the following determinant polynomial is not identically zero.

Write the projected line $i$ as $(u_i,v_i)+y(s_i,t_i)$, where $(u_i,v_i)=\Phi(p_i)$ and $(s_i,t_i)=\Phi(d_i)$. Its equation in planar coordinates $(x,z)$ is
\[
t_i x-s_i z+s_iv_i-t_iu_i=0.
\]
Impose the following constraint for the triple:
\[
\boxed{f(\mathbf a,\mathbf b)=\det\begin{pmatrix}
t_1&-s_1&s_1v_1-t_1u_1\\
t_2&-s_2&s_2v_2-t_2u_2\\
t_3&-s_3&s_3v_3-t_3u_3
\end{pmatrix}\ne0.}
\]
Suppose $(x,z)$ lies on all three projected lines. For each $i$, $x-u_i=y_is_i$ and $z-v_i=y_it_i$ for some $y_i\in\mathbb R$, so $t_i(x-u_i)-s_i(z-v_i)=t_iy_is_i-s_iy_it_i=0$. Thus $(x,z,1)^\top$ is a nonzero kernel vector and the determinant is zero. Conversely, for two nonparallel projected lines, eliminating $x,z$ using their equations leaves a nonzero constant precisely when their intersection misses the third line.

\paragraph{Why is the determinant not identically zero?}
We may choose $\mathbf a,\mathbf b$ separately for this triple; we only need one choice making its determinant nonzero. We choose the second coordinate to make the third line horizontal, then the first coordinate to separate its intersections with the other two lines. The projected third line is
\[
\Phi(\ell_3)=
\left\{
\begin{pmatrix}
\mathbf a^\top p_3+y\mathbf a^\top d_3\\
\mathbf b^\top p_3+y\mathbf b^\top d_3
\end{pmatrix}
:y\in\mathbb R
\right\}.
\]

\textbf{Step 1: Choose the second coordinate.}
For any vector $\mathbf b$ with $\mathbf b^\top d_i\ne0$ for $i=1,2$, let $q_{i,\mathbf b}$ be the unique point on the original line $\ell_i$ satisfying $\mathbf b^\top q_{i,\mathbf b}=\mathbf b^\top p_3$.

We show that there exists a vector $\mathbf b$ satisfying all four conditions
\[
\mathbf b^\top d_3=0,\qquad
\mathbf b^\top d_1\ne0,\qquad
\mathbf b^\top d_2\ne0,\qquad
q_{1,\mathbf b}\ne q_{2,\mathbf b}.
\]
The first three conditions make the third image horizontal if it does not collapse, and the other two images nonhorizontal. The fourth allows us to separate the images of $q_{1,\mathbf b}$ and $q_{2,\mathbf b}$ using the first coordinate in Step~2.

If $\ell_1,\ell_2$ are disjoint, the fourth condition holds automatically. If they meet at $q$, it suffices to additionally require $\mathbf b^\top(q-p_3)\ne0$, since then neither $q_{i,\mathbf b}$ can equal $q$.

All these algebraic conditions can be satisfied simultaneously: $d_1,d_2$ are not parallel to $d_3$, and in the intersecting case neither is $q-p_3$ since $q\notin\ell_3$. Each inequality thus excludes a proper subspace of the space perpendicular to $d_3$. Finitely many proper subspaces cannot cover that space. Choose such a $\mathbf b$ and write $q_i=q_{i,\mathbf b}$ for $i=1,2$.

\textbf{Step 2: Choose the first coordinate.}
Choose $\mathbf a$ so that
\[
\mathbf a^\top(q_1-q_2)\ne0,\qquad
\mathbf a^\top d_3\ne0.
\]
Both vectors are nonzero, so we can satisfy these two inequalities simultaneously. The first condition separates the projected points $\Phi(q_1),\Phi(q_2)$; the second keeps $\ell_3$ from collapsing to a point.

The horizontal third image meets the first two at distinct points $\Phi(q_1),\Phi(q_2)$ (Figure~\ref{fig:horizontal-projection}). Thus the first and third are nonparallel and their intersection misses the second, giving $f(\mathbf a,\mathbf b)\ne0$. The final projection need not make any line horizontal: we have only shown that this triple's determinant polynomial is not identically zero.

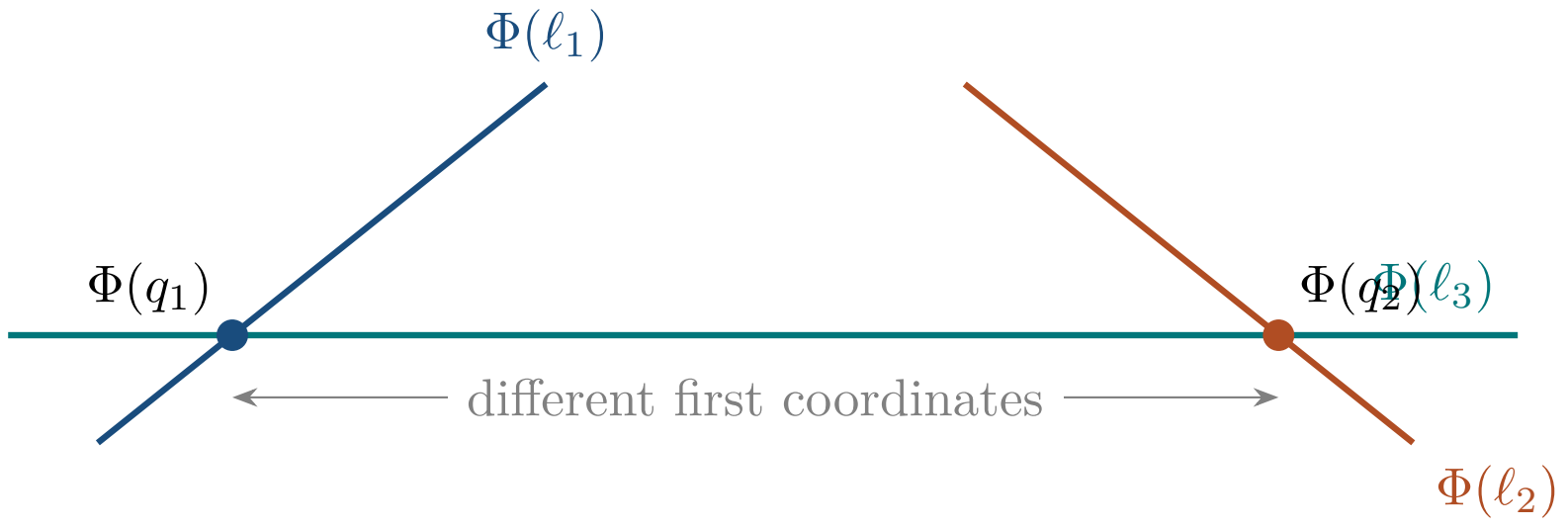
\begin{figure}[!htbp]
\centering
\begin{tikzpicture}[font=\small,>=Stealth,y=.8cm]
\draw[proofturq,very thick] (.4,1)--(10.5,1) node[above left] {$\Phi(\ell_3)$};
\draw[proofblue,very thick] (1,.1)--(4,3.1) node[above] {$\Phi(\ell_1)$};
\draw[prooforange,very thick] (6.8,3.1)--(9.8,.1) node[below right] {$\Phi(\ell_2)$};
\fill[proofblue] (1.9,1) circle (3pt);
\fill[prooforange] (8.9,1) circle (3pt);
\node[above left] at (1.9,1) {$\Phi(q_1)$};
\node[above right] at (8.9,1) {$\Phi(q_2)$};
\draw[<->,gray] (1.9,.48)--(8.9,.48) node[midway,fill=white] {different first coordinates};
\end{tikzpicture}
\caption{For an originally nonconcurrent triple, choose the second coordinate to make the third line horizontal, and the first coordinate to separate the two intersections with that line.}
\label{fig:horizontal-projection}
\end{figure}

\subsection{Finding one projection satisfying all constraints}\label{sec:projection-constraints}
Let $f_1,\ldots,f_N$ be all the constraint polynomials above. Each is nonzero and has degree at most four: the mark-separation constraints are linear, the two-vector determinants are quadratic, and the triple determinants have two linear columns and one quadratic column. Their product
\[
G(\mathbf a,\mathbf b)=\prod_{s=1}^N f_s(\mathbf a,\mathbf b)
\]
is therefore a nonzero polynomial of degree at most $4N$. Finding a choice with $G\ne0$ is equivalent to satisfying every constraint simultaneously.

A nonzero polynomial of total degree at most $B_0$ in $k$ variables cannot vanish at every point of an integer grid $\{0,\ldots,B_0\}^k$. For one variable, this follows from the bound on the number of roots. For more variables, regard the polynomial as a univariate polynomial in its last variable. If it vanished on the grid, every coefficient polynomial would vanish on the smaller grid, and induction would imply that all coefficients are zero.

Apply this fact with $B_0=4N$ to the $2(r+1)$ entries of $\mathbf a,\mathbf b$. Testing the at most $(4N+1)^{2(r+1)}$ integer choices takes polynomial time, since $r$ is fixed and $N$ is polynomial in the number of marks and lines.

We need not compute $G$: each candidate is tested against the individual constraints using exact arithmetic. To identify the originally nonconcurrent triples, we test whether $p_1+y_1d_1=p_2+y_2d_2=p_3+y_3d_3$ has a solution by Gaussian elimination over $\mathbb Q$. The original coordinates and candidate entries have polynomial bit length, as do their images. Each projected line is specified by the integer-coefficient equation through two of its designated marks.

Finally, by the triple constraints, every concurrent triple of projected lines was originally concurrent. By (P4), the original common point was a designated mark. The image of this mark remains on all three projected lines and, since those lines are distinct, is their unique common point. Thus every unmarked point lies on at most two lines.
\end{proof}

\section{Proof of \autoref{thm:mainfull}}
\label{sec:alternative}

We first establish hardness for mark-only hitting sets.

\autoref{vchard} gives an NP-hard gap for $r$-uniform hypergraphs $H=(V,E)$ with $n=|V|$ and maximum degree at most $d=O(1)$.

\textbf{YES case:} There exists a vertex cover $C$ with
\[
|C|\leq \left(\frac{1}{r-1}+a\right)n.
\]

\textbf{NO case:} By \autoref{vchard}, whenever $W\subseteq V$ satisfies $|W|\geq3an$, we have
\[
|E(W)|\geq\beta|E|,\quad E(W)=\{e\in E:e\subseteq W\},\quad \beta=ra/d>0.
\]

\paragraph{The line arrangement.}
We use the construction in Section \ref{sec:marks}.
Recall each vertex has $ M^{r-1} $ marks, and every constructed line corresponding to an edge $e$ contains exactly the marks
$ m(v,Z+jT_{e,v}),\qquad v\in e. $ 
Let $N=|\mathcal P|=nM^{r-1}$ be the total number of marks.


\paragraph{Hardness gap for mark-only solutions.}
For now, consider the restricted problem in which we are only allowed to select points from the designated set of marks $\mathcal P$.
By Lemma~\ref{lem:projection}, the projection does not change the relation between marks and lines. 
Thus it is sufficient to show that the problem is NP-hard to approximate before projection.

Let
$ 
\mathrm{OPT}_{\mathrm{marks}}
=\min\{|Q|:Q\subseteq\mathcal P,\ Q\text{ hits every line}\}
$ denote the minimum size of a mark-only hitting set.
We will establish an NP-hard gap for this restricted problem before considering arbitrary hitting points.

\textbf{YES case.} Take a small vertex cover $C$ and select all the marks associated with its vertices. This hits every line and uses at most
\[
\boxed{\mathrm{OPT}_{\mathrm{marks}}\leq\left(\frac1{r-1}+a\right)N.}
\]

\textbf{NO case.} Suppose for a contradiction that there is a mark-only hitting set $Q\subseteq\mathcal P$  of size at most $ (1-5a)  N $.
At least a $5a$ fraction of all the marks are unselected. For each index $U\in B$, call $ \{ m(v,U): v \in V  \}$ the \emph{column} for $U$ and define
\[
S_U=\{v:m(v,U)\notin Q\}
\]
the set of vertices corresponding to unselected marks in the column for $U$.

Since each unpicked mark belongs in some column, if we sum the number of unpicked marks in each column we get at least $5aN$, that is,  $\sum_{ U \in [M]^{r-1} }   |S_U|  \geq 5aN  $.  Thus, 
\[
\frac1{M^{r-1}}\sum_{U\in B}\frac{|S_U|}{n} \geq 5a.
\]
Let us show, the indices $G=\{U \in B:|S_U| \geq 3an\}$ of the set of columns for which at least $3an$ marks are not picked has size at least $ 2 a M^{r-1} $.
Let $f=|G|/M^{r-1}$  be the fraction of columns for which at least  $3an$ marks are not picked. 
For the other $1-f$ fraction of columns less than $3an $ marks are not picked.
Therefore $\frac1{M^{r-1}}\sum_{U\in B} |S_U|$, the average number of marks per column that is not picked over all $U \in [M]^{r-1}$ is at most $ fn + 3an(1-f) $.
So $5a\leq\frac{1}{M^{r-1}}\sum_{U\in B}\frac{|S_U|}{n}
\leq f+(1-f)3a\leq f+3a. $ or $f \geq 2a$.

By the NO-case guarantee of \autoref{vchard}, $|E(S_U)|\geq \beta |E|$ for every $U\in G$.

\begin{figure}[!htbp]
\centering
\includegraphics[width=.70\linewidth]{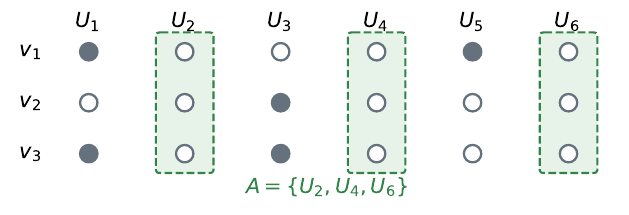}
\caption{For $e=\{v_1,v_2,v_3\}$, the indices $U_2,U_4,U_6$ belong to $A$. Empty circles represent unselected marks.}
\label{fig:common-indices}
\end{figure}

For each edge $e\in E$, define $A_e=\{U\in B:e\subseteq S_U\}$. Counting the pairs $(U,e)$ with $e\subseteq S_U$ in two ways gives
\[
\sum_{e\in E}|A_e|=\sum_{U\in B}|E(S_U)|
\geq |G|\beta |E|\geq 2a\beta M^{r-1}  |E|.
\]
Thus some single edge $e$ satisfies
\[
|A_e|\geq2a\beta M^{r-1}\geq a\beta M^{r-1}.
\]
Set $A=A_e$. Every vertex in $e$ has an unselected mark at every index in $A$. Figure~\ref{fig:common-indices} illustrates this set of indices.

Although every vertex of $e$ has an unselected mark at every index in $A$, an arbitrary choice of these marks need not lie on a constructed line. We must find unselected marks whose indices have the form $Z+jT_{e,v}$ for a common pair $(Z,j)$. This is precisely what the dense-pattern theorem guarantees.

Now apply \autoref{thm:dense_patterns} to the dense set $A$, with the $r$ vectors $T_{e,v}$ for $v\in e$. By the choices of $K$, $M$, $T$, and $\alpha$ in Section~\ref{sec:marks}, the hypotheses of the theorem hold.

It guarantees a pair $(Z,j)$ such that
\[
Z+jT_{e,v}\in A\qquad\forall v\in e.
\]
But the line corresponding to $(e,Z,j)$ contains exactly the marks
\[
m(v,Z+jT_{e,v}),\qquad v\in e.
\]

None of these marks belongs to $Q$.

Since $Q$ is restricted to designated marks, it cannot hit this line at any other point. Therefore, $Q$ misses this line, contradicting the assumption that $Q$ is a mark-only hitting set.

This proves
\[
\boxed{\mathrm{OPT}_{\mathrm{marks}}>(1-5a)N.}
\]

\paragraph{From mark-only to unrestricted solutions.}
The input to the unrestricted Hitting Lines problem consists only of the projected lines; the designated marks are used solely in the analysis of the reduction.
Let $\mathrm{OPT}$ denote the unrestricted Hitting Lines
optimum in the projected planar arrangement. Since every unmarked point hits at most two
lines, each containing designated marks, we can replace
each unmarked point by at most two marks without losing
coverage. Consequently,
\[
\mathrm{OPT}\leq\mathrm{OPT}_{\mathrm{marks}}
\leq2\mathrm{OPT}.
\]
Combining this with the preceding bounds, we obtain
$\mathrm{OPT}\leq(\frac{1}{r-1}+a)N$ in the YES case
and $\mathrm{OPT}>\frac{1-5a}{2}N$ in the NO case.

\subsection{Hardness for every constant approximation factor}

Fix an arbitrary constant $\rho\geq1$.
To establish NP-hardness of approximation within a
factor of $\rho$, it suffices to choose $r$ and $a$
such that the NO-case lower bound exceeds $\rho$
times the YES-case upper bound:
\[
\rho\left(\frac1{r-1}+a\right)<\frac{1-5a}{2}.
\]
The ratio between the two bounds is
\[
\frac{1-5a}{2\left(\frac1{r-1}+a\right)}.
\]
As $a$ approaches zero, this ratio approaches
\[
\frac{r-1}{2}.
\]
Choose an integer $r>2\rho+1$ and then a sufficiently
small positive rational number $a$.

The resulting gap exceeds $\rho$. A polynomial-time
$\rho$-approximation algorithm would distinguish the
YES and NO cases by comparing the cardinality of its
solution with $(1-5a)N/2$.

\paragraph{Numerical bounds for Hitting Lines.}
For fixed $\rho$, the parameters $r$, $a$, and $K$ are fixed. Let $m$ be the number of output lines and $n$ the number of source vertices. For any source edge $e$, the construction includes a line with $j=1$ for each $Z\in\{T+1,\ldots,M-T\}^{r-1}$, since $\|T_{e,v}\|_\infty\leq T$ for every $v\in e$. These lines are distinct and remain distinct under projection. Thus $m\geq(M-2T)^{r-1}\geq n$, using $M\geq4T$ and $T\geq n$.

The original marks have polynomially bounded integer coordinates, since their heights are at most $n$ and their index coefficients are at most $M=n^{O_\rho(1)}$. The projection in Section~\ref{sec:projection-constraints} uses integer entries from a grid of polynomial size in $n$, so the projected marks also have integer coordinates of magnitude $n^{O_\rho(1)}$. Taking the equation through two such marks uses differences of coordinates and differences of products of coordinates. Therefore every output line admits an integer equation whose coefficients have magnitude at most a bound $W=n^{O_\rho(1)}$. Since $m\geq n$, this bound is polynomial in $m$ for fixed $\rho$. In particular, writing these integers in unary still requires only polynomial output size and time. The gap threshold can be rounded down to an integer of polynomial magnitude. This proves strong NP-hardness for Hitting Lines.

\paragraph{Transfer to Point Line Cover.}
We now extend the hardness result to Point Line Cover
using point--line duality.
Projective duality establishes a correspondence between
points and lines that preserves incidence
\cite[Section~2.2]{HartleyZisserman2004}.
We use its standard affine form, which establishes
a correspondence between points and nonvertical lines
in the plane~\cite[Section~8.2]{DeBergEtAl2008}.

First, we ensure that none of the $m$ input lines is vertical. Write each line as $a_\ell x+b_\ell y+c_\ell=0$ with integer coefficients of magnitude at most $W$. Apply the invertible change of coordinates
$(x',y')=(x+ty,y)$. In the new coordinates, the equation
becomes
\[
a_\ell x'+(b_\ell-ta_\ell)y'+c_\ell=0.
\]
For each line, at most one value of $t$ makes the
coefficient of $y'$ zero. Hence some integer
$t\in\{0,\ldots,m\}$ makes every input line nonvertical,
and we can find such a $t$ in polynomial time.
The new coefficients have magnitude at most $(m+1)W$. The transformation preserves incidences and nonparallelism. We use $x,y$ to denote the resulting coordinates.

\begin{figure}[!htbp]
\centering
\input{figures/point_line_duality.tex}
\caption{Point--line duality sends three lines concurrent
at $p=(1,2)$ to three collinear dual points on the dual
line $p^*: \eta=\xi-2$. Hitting the three original lines
with $p$ is equivalent to covering their three dual
points with $p^*$.}
\label{fig:point-line-duality}
\end{figure}
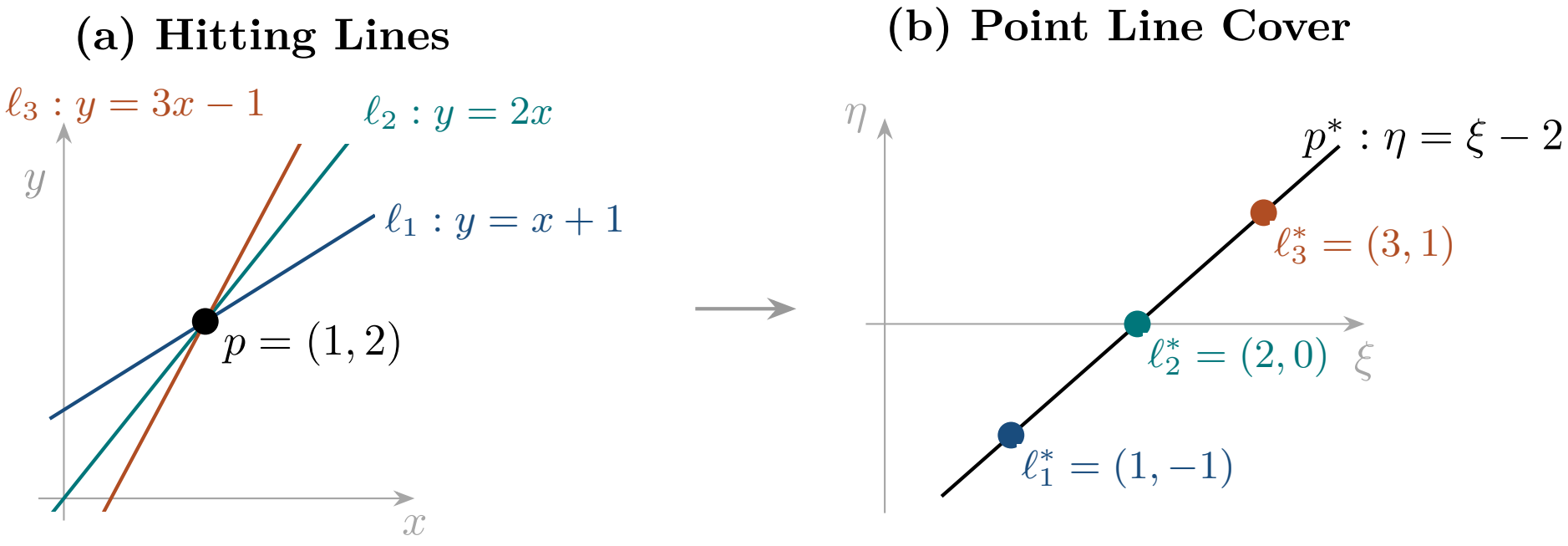

In the dual plane with coordinates $(\xi,\eta)$,
define the \emph{dual line} of a point $p=(x_p,y_p)$
to be $p^*:\eta=x_p\xi-y_p$, and the \emph{dual point}
of a nonvertical line $\ell:y=m_\ell x+b_\ell$ to be
$\ell^*=(m_\ell,-b_\ell)$.
This correspondence preserves incidence, since
\[
p\in\ell
\quad\Longleftrightarrow\quad y_p=m_\ell x_p+b_\ell
\quad\Longleftrightarrow\quad \ell^*\in p^*.
\]
Figure~\ref{fig:point-line-duality} illustrates the
incidence correspondence.

The Point Line Cover instance consists of the dual
points $\ell^*$, one for each input line.
Every hitting set of points gives a cover of these
dual points by the corresponding dual lines, of the
same cardinality.

Conversely, every nonvertical line in the dual plane
has the form $\eta=u\xi-v$ for some $u,v\in\mathbb{R}$
and is the dual of the point $(u,v)$.
Since the original lines are pairwise nonparallel,
their slopes $m_\ell$ are distinct.
Thus a vertical line in the dual plane contains at
most one input point and can be replaced by a
nonvertical line through that point (or discarded
if it contains none), without increasing the size
of the cover.
After these replacements, each line in a dual cover
corresponds to an ordinary point in the original
plane. The incidence equivalence above shows that
these points hit all original lines.
The inverse coordinate transformation recovers
a solution in the original coordinates.

Consequently, the two instances have the same optimum. In terms of the integer coefficients, each dual point has coordinates
\[
\left(-\frac{a_\ell}{b_\ell-ta_\ell},\frac{c_\ell}{b_\ell-ta_\ell}\right).
\]
The magnitude of every numerator and denominator is at most $(m+1)W$, which is polynomial in $m$ for fixed $\rho$. Changing signs to make the denominators positive and reducing the fractions preserves these bounds. The dual instance therefore has polynomial size even when the numerators and denominators are written separately in unary, and the reduction remains deterministic polynomial time. Equality of optima preserves the gap, proving strong NP-hardness for Point Line Cover with rational input coordinates.

This proves \autoref{thm:mainfull}.
\section{Proof of \autoref{thm:point-guarding}}
\label{sec:point-guarding}

Given a closed simple polygon $P$, a point $g\in P$ \emph{sees} a point $p\in P$ if the segment joining $g$ and $p$ lies entirely in $P$. In the \emph{Point Guarding} problem, the goal is to find a minimum-cardinality set of points in $P$ that collectively see every point of $P$.
A polygon is \emph{weakly visible from an edge} if each point of the polygon sees some point of that boundary edge. The \emph{link diameter} of a polygon is the maximum, over all pairs of points in the polygon, of the minimum number of straight segments in a path joining them within the polygon.

Brod\'en, Hammar, and Nilsson~\cite[Section~3.2]{BrodenHammarNilsson2001} used a gap-preserving reduction from Hitting Lines to Point Guarding in polygons of link diameter at most two. Bhattacharya, Ghosh, and Roy~\cite[Section~5]{BhattacharyaGhoshRoy2017} used a related spike construction for polygons weakly visible from an edge. To transfer the gap in \autoref{thm:mainfull}, we specify spike widths and a rounding grid for which a guard seeing several tips corresponds to a point hitting all the associated lines. This yields exact equality of the two optima with polynomially bounded integer polygon coordinates on our hard instances.

\Needspace{7\baselineskip}
The following lemma transfers the hardness gap without any loss in the approximation factor.

\begin{lemma}\label{lem:guard-reduction}
Given $m\geq1$ pairwise nonparallel, nonvertical lines with integer coefficients of magnitude at most an integer $W\geq2$, we can construct in deterministic polynomial time a polygon with the geometric properties in \autoref{thm:point-guarding}, $3m+4$ vertices with integer coordinates of magnitude $O(W^8)$ (and hence bit length $O(\log W)$). The minimum number of hitting points equals the minimum number of guards.
\end{lemma}

\begin{proof}
Write the input lines as $\ell_i:A_ix+B_iy+C_i=0$, for $i\in[m]$, and let $f_i(x)=-(A_ix+C_i)/B_i$. Thus $\ell_i$ is the graph of $f_i$.

\paragraph{Constructing the polygon.}
Set
\[
R=4W^2+1,\qquad Y=2W(R+2),\qquad
D=2R+1,\qquad S=1000W^3D.
\]
We start with the rectangle $B=[-R,R]\times[-Y,Y]$, whose half-width is $R$ and whose half-height is $Y$. Along its right edge $x=R$, we attach one narrow triangular spike per input line, as illustrated in Figure~\ref{fig:guarding-spikes}. A spike is a small triangular protrusion that extends one unit to the right of the rectangle and is approximately aligned with its input line. Thus $D=2R+1$ is the maximum horizontal distance from a point in $B$ to the pointed end of a spike. The quantity $1/S$ controls the width of the spikes.

The parameters $R,Y$ ensure that all pairwise line intersections lie strictly inside $B$. Indeed, Cramer's rule shows that both coordinates of a pairwise intersection have magnitude at most $2W^2$: each denominator is a nonzero integer and each numerator is a difference of two products of coefficients. In particular, all pairwise intersections and the points $(0,f_i(0))$ lie in $B$.

\begin{figure}[!htbp]
\centering
\begin{tikzpicture}[scale=.88,font=\small,>=Stealth]
\fill[prooflight] (0,0)--(8,0)--(8,.34)--(9,.2)--(8,.66)--(8,1.84)--(9,2)--(8,2.16)--(8,3.34)--(9,3.8)--(8,3.66)--(8,4)--(0,4)--cycle;
\draw[thick] (0,0)--(8,0)--(8,.34)--(9,.2)--(8,.66)--(8,1.84)--(9,2)--(8,2.16)--(8,3.34)--(9,3.8)--(8,3.66)--(8,4)--(0,4)--cycle;
\draw[gray,densely dashed] (8,0)--(8,4);
\draw[proofblue,very thick] (0,0)--(0,4);
\draw[proofblue,dashed] (0,1.1)--(9,3.8);
\draw[proofturq,dashed] (0,2)--(9,2);
\draw[prooforange,dashed] (0,2.9)--(9,.2);
\fill (3,2) circle (2.6pt) node[above right] {$g$};
\node at (4.6,3.65) {Rectangle $B$};
\node[below] at (0,0) {$-R$};
\node[below] at (8,0) {$R$};
\node[below] at (9,0) {$R+1$};
\node[above left] at (0,4) {$Y$};
\node[left] at (0,0) {$-Y$};
\node[rotate=90,above,proofblue] at (-.30,2) {visibility edge};
\draw[<-,gray] (8,1.84)--(7.4,1.55) node[left,text=black] {mouth};
\draw[<-,gray] (9,3.8)--(10.15,4.15) node[above left,text=black] {tip $(R+1,\widehat v_1)$};
\node[proofblue,right] at (9,3.55) {$\Delta_1$};
\node[proofturq,right] at (9,2) {$\Delta_2$};
\node[prooforange,right] at (9,.2) {$\Delta_3$};
\draw[gray,thin] (0,-.37)--(0,-.90) (9,-.37)--(9,-.90);
\draw[<->,gray] (0,-.75)--(9,-.75) node[midway,fill=white,text=black] {$D=2R+1$};
\end{tikzpicture}
\caption{Overall construction. The rectangle $B$ contains the pairwise intersections of the input lines (dashed). One triangular spike is attached for each line; all mouths lie on $x=R$ and all tips on $x=R+1$. The guard $g$ sees the three spikes corresponding to the lines through it. The dimensions are not to scale, and the small rounding offsets are omitted.}
\label{fig:guarding-spikes}
\end{figure}
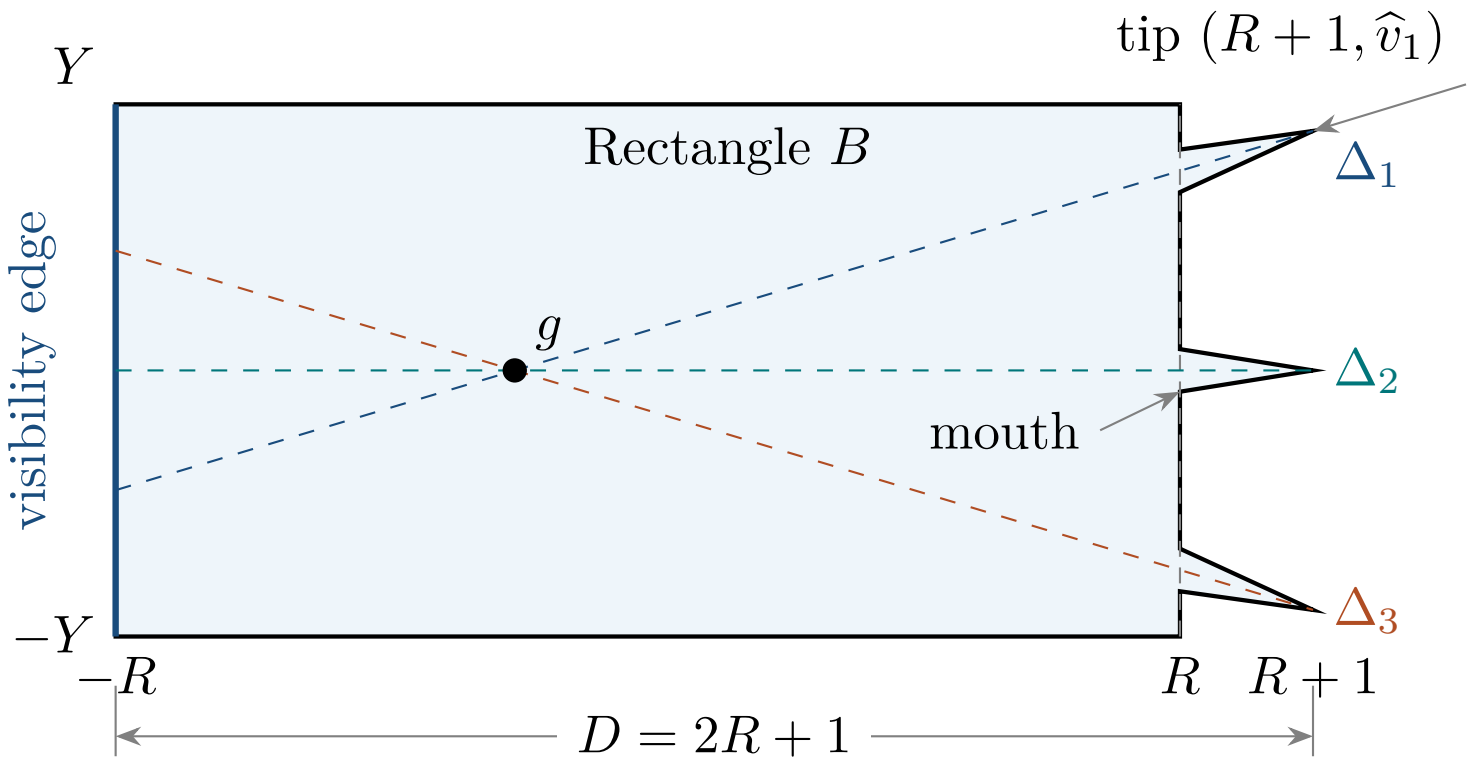

For each input line $\ell_i$, let $u_i=f_i(R)$ and $v_i=f_i(R+1)$ be the second coordinates of its intersections with the vertical lines $x=R$ and $x=R+1$, respectively. To obtain integer polygon vertices of polynomial magnitude after scaling by $S$, round these heights down to multiples of $1/S$:
\[
\widehat u_i=\frac{\lfloor Su_i\rfloor}{S},
\qquad
\widehat v_i=\frac{\lfloor Sv_i\rfloor}{S}.
\]
Thus $|\widehat u_i-u_i|<1/S$ and $|\widehat v_i-v_i|<1/S$.

The spike $\Delta_i$ is the triangle with vertices
\[
(R,\widehat u_i-16/S),\qquad (R,\widehat u_i+16/S),\qquad (R+1,\widehat v_i).
\]
Its side on $x=R$ is called the \emph{mouth}: it is the opening through which a guard in the rectangle can see into the spike. The mouth has midpoint $(R,\widehat u_i)$ and length $32/S$. Its third vertex $(R+1,\widehat v_i)$ is called the \emph{tip}, the pointed end of the protrusion. The mouth midpoint and tip lie within vertical distance $1/S$ of the input line (Figure~\ref{fig:guarding-spike-detail}). The mouth narrows as $S$ increases. The mouths lie strictly inside the right edge of $B$, since $|f_i(x)|\leq W(R+2)$ for $x\in[R,R+1]$ and $|\widehat u_i\pm16/S|\leq W(R+2)+17/S<Y$.

We show that every point $g\in\ell_i\cap B$ sees the entire spike $\Delta_i$, as illustrated in Figure~\ref{fig:guarding-spike-detail}. If $g=(x_g,y_g)$ lies to the left of the mouth, let $(R,y_s)$ be the intersection of the segment from $g$ to the tip with $x=R$. Since $y_g=f_i(x_g)$, the signed deviation $y-f_i(x)$ is zero at $g$ and has magnitude at most $1/S$ at the tip. It varies affinely along the segment, so $|y_s-u_i|\leq1/S$. Consequently,
\[
|y_s-\widehat u_i|\leq |y_s-u_i|+|u_i-\widehat u_i|\leq 2/S<16/S.
\]
The segment from $g$ to the tip therefore crosses the interior of the mouth. Thus the triangle formed by $g$ and the two mouth endpoints, together with $\Delta_i$, forms a convex quadrilateral: its diagonals, the mouth and the segment from $g$ to the tip, intersect in their interiors. The former triangle lies in $B$, so every segment from $g$ to a point of $\Delta_i$ lies in $B\cup\Delta_i$. If $x_g=R$, then $g=(R,u_i)$ lies on the mouth and sees the entire spike by convexity of $\Delta_i$.

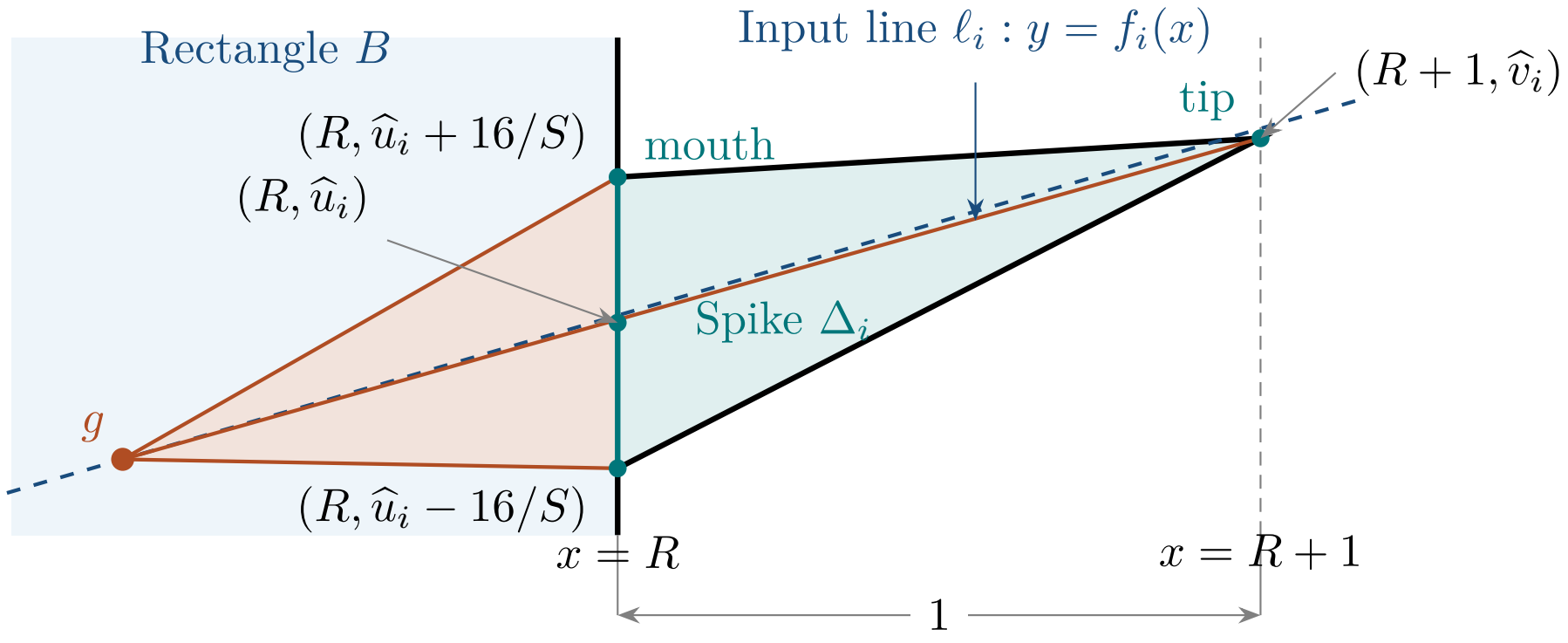
\begin{figure}[!htbp]
\centering
\begin{tikzpicture}[scale=.92,font=\small,>=Stealth]
\fill[prooflight] (-5.0,-1.25) rectangle (0,2.85);
\coordinate (guard) at ($(0,.56)!-.77!(5.30,2.10)$);
\fill[prooforange!16] (guard)--(0,-.70)--(0,1.70)--cycle;
\fill[proofturq!12] (0,-.70)--(0,1.70)--(5.30,2.02)--cycle;
\draw[gray,densely dashed] (0,-1.25)--(0,2.85);
\draw[gray,densely dashed] (5.30,-1.25)--(5.30,2.85);
\draw[very thick] (0,-1.25)--(0,-.70)--(5.30,2.02)--(0,1.70)--(0,2.85);
\draw[proofturq,very thick] (0,-.70)--(0,1.70);
\draw[prooforange,thick] (0,-.70)--(guard)--(0,1.70);
\draw[proofblue,dashed,thick] ($(0,.56)!-0.95!(5.30,2.10)$)--($(0,.56)!1.16!(5.30,2.10)$);
\draw[prooforange,thick] (guard)--(5.30,2.02);
\fill[prooforange] (guard) circle (2.7pt) node[above left] {$g$};
\fill[proofturq] (0,-.70) circle (2.1pt);
\fill[proofturq] (0,1.70) circle (2.1pt);
\fill[proofturq] (0,.50) circle (2.1pt);
\fill[proofturq] (5.30,2.02) circle (2.1pt);
\node[above left] at (-.10,1.70) {$(R,\widehat u_i+16/S)$};
\node[below left] at (-.10,-.70) {$(R,\widehat u_i-16/S)$};
\draw[<-,gray] (0,.50)--(-1.9,1.18) node[above left,text=black] {$(R,\widehat u_i)$};
\draw[<-,gray] (5.30,2.02)--(5.92,2.56) node[right,text=black] {$(R+1,\widehat v_i)$};
\node[proofblue,above] at (-2.9,2.42) {Rectangle $B$};
\node[proofblue,above] at (2.95,2.57) {Input line $\ell_i:y=f_i(x)$};
\draw[->,proofblue] (2.95,2.48)--(2.95,1.34);
\node[proofturq] at (1.37,.51) {Spike $\Delta_i$};
\node[proofturq,above right] at (.07,1.70) {mouth};
\node[proofturq,above left] at (5.24,2.02) {tip};
\draw[gray,thin] (0,-1.25)--(0,-1.91) (5.30,-1.25)--(5.30,-1.91);
\node at (0,-1.39) {$x=R$};
\node at (5.30,-1.39) {$x=R+1$};
\draw[<->,gray] (0,-1.91)--(5.30,-1.91) node[midway,fill=white,text=black] {$1$};
\end{tikzpicture}
\caption{Close-up and visibility of one spike. A guard $g\in\ell_i\cap B$ sees the rounded tip through the interior of the mouth. The orange segments from $g$ to the mouth endpoints bound a triangle in $B$ that, together with the spike, forms a convex quadrilateral. Hence $g$ sees the entire spike. The dimensions and rounding offsets are not to scale.}
\label{fig:guarding-spike-detail}
\end{figure}

At each of the integer abscissas $R,R+1$, the values of any two distinct $f_i,f_j$ differ by at least $1/W^2$, since their denominators have magnitude at most $W$. Their order cannot change on $[R,R+1]$, because their intersection lies inside $B$. Suppose $f_i<f_j$ on this interval. After rounding, the gap between the upper mouth endpoint of $\Delta_i$ and the lower mouth endpoint of $\Delta_j$ is at least $1/W^2-34/S>0$. The gap between their tips is at least $1/W^2-2/S>0$. By linear interpolation between these endpoints, the spikes remain separated throughout $[R,R+1]$ and are therefore pairwise disjoint. Thus $P=B\cup\bigcup_i\Delta_i$ is a simple polygon with $3m+4$ vertices; its only reflex vertices are the mouth endpoints on $x=R$.

For a guard $g$ and a point $p$ of $P$, the \emph{sight segment} is the straight line segment joining $g$ and $p$; the guard sees $p$ if and only if this segment lies entirely in $P$.
Write $\OPT_{\mathrm{lines}}$ for the minimum number of hitting points and $\OPT_{\mathrm{guards}}$ for the minimum number of guards.

\Needspace{6\baselineskip}
\paragraph{From hitting points to guards.}
Given a hitting set, discard points hitting no lines and place a guard directly at every remaining hitting point in $B$. Since all pairwise line intersections lie in $B$, a hitting point outside $B$ can hit only one input line, say $\ell_i$. Replace such a point by $(0,f_i(0))\in\ell_i\cap B$ and place a guard there. Since every point of $\ell_i\cap B$ sees all of $\Delta_i$, every spike is guarded. These guards also see all of $B$ by convexity, so they guard the entire polygon. Therefore
\[
\OPT_{\mathrm{guards}}\leq\OPT_{\mathrm{lines}}.
\]

\Needspace{7\baselineskip}
\paragraph{From guards to hitting points.}
The main difficulty in this direction is that a guard need not lie on an input line to see the tip of its corresponding spike. To convert a guard into a hitting point, we first prove that seeing a tip forces the guard to be close to the associated line (Fact~1), and then prove that all the lines associated with the tips seen by a guard must have a common intersection (Fact~2).

\medskip
\noindent\textbf{Fact 1 (Geometric).} A guard outside $B$ sees at most one spike tip. If a guard $g=(x_g,y_g)\in B$ sees the tip of spike $\Delta_i$, then
\begin{equation}\label{eq:guard-necessary}
|y_g-f_i(x_g)|\leq18D/S,
\qquad
|A_ix_g+B_iy_g+C_i|\leq18WD/S.
\end{equation}
\emph{Proof of Fact 1.} A guard outside $B$ lies in a single spike and can see no other spike's tip, since a sight segment between two distinct spikes would remain in $x>R$, where the spikes are disjoint.

Suppose now that $g\in B$ sees the tip of $\Delta_i$. Its sight segment must meet $x=R$ in the mouth at some point $s=(R,y_s)$, where $|y_s-u_i|\leq17/S$ by construction. Let $t_i=(R+1,\widehat v_i)$ be the tip, whose deviation from $\ell_i$ is $\widehat v_i-v_i$, of magnitude at most $1/S$. Since $s$ lies on the segment joining $g$ and $t_i$, we can write $s=\lambda g+(1-\lambda)t_i$, where $\lambda=1/(R+1-x_g)\geq1/D$ follows by comparing the first coordinates. For a point $(x,y)$ on the sight segment, the signed deviation $y-f_i(x)$ varies affinely along the segment, so
\[
y_s-u_i=\lambda(y_g-f_i(x_g))+(1-\lambda)(\widehat v_i-v_i).
\]
Since $0<\lambda\leq1$, the triangle inequality gives
\[
\lambda|y_g-f_i(x_g)|
\leq |y_s-u_i|+(1-\lambda)|\widehat v_i-v_i|
\leq18/S.
\]
Dividing by $\lambda$ gives the first bound in \eqref{eq:guard-necessary}; multiplying by $|B_i|\leq W$ gives the second. This proves Fact~1. Figure~\ref{fig:guard-geometric-algebraic}(a) illustrates the bound; Figure~\ref{fig:guard-geometric-algebraic}(b) illustrates the common intersection proved next.
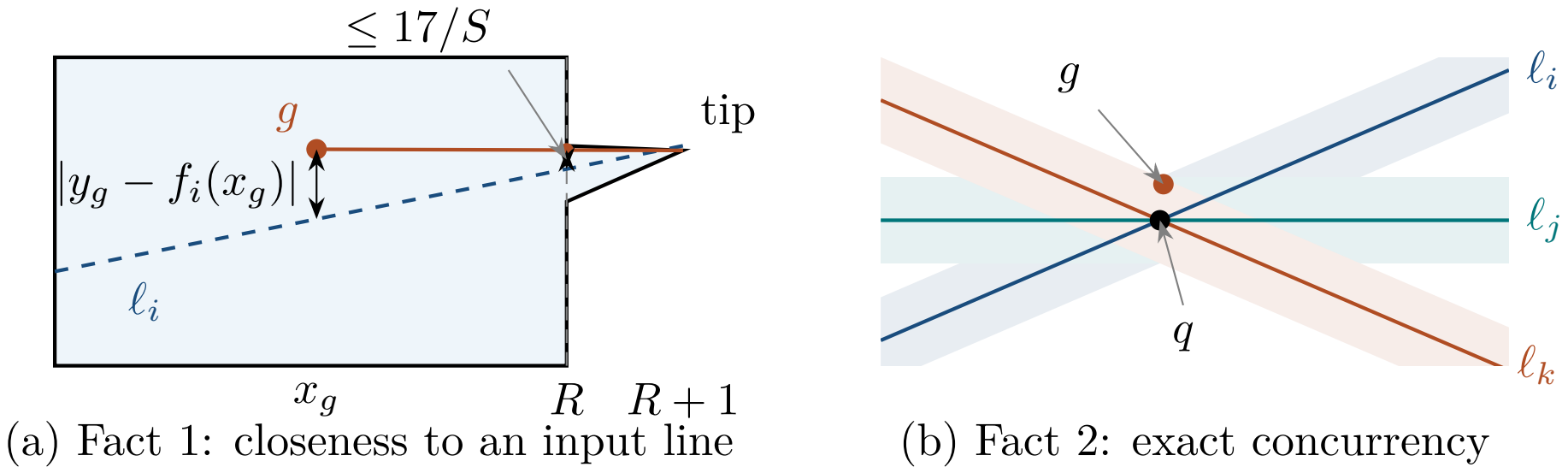
\begin{figure}[!htbp]
\centering
\begin{tikzpicture}[scale=0.90,font=\small,>=Stealth]
\begin{scope}
\fill[prooflight] (0,0)--(4.4,0)--(4.4,1.41)--(5.4,1.85)--(4.4,1.89)--(4.4,2.65)--(0,2.65)--cycle;
\draw[thick] (0,0)--(4.4,0)--(4.4,1.41)--(5.4,1.85)--(4.4,1.89)--(4.4,2.65)--(0,2.65)--cycle;
\draw[gray,densely dashed] (4.4,0)--(4.4,2.65);
\draw[proofblue,dashed,thick] (0,.81)--(5.4,1.89);
\coordinate (g) at (2.25,1.86);
\coordinate (base) at (2.25,1.26);
\coordinate (mouth) at (4.4,1.85317);
\draw[prooforange,thick] (g)--(5.4,1.85);
\fill[prooforange] (g) circle (2.5pt) node[above left] {$g$};
\fill[prooforange] (mouth) circle (1.7pt);
\draw[<->,black,thin] (base)--(g) node[midway,left] {$|y_g-f_i(x_g)|$};
\draw[<->,black,thin] (4.4,1.69)--(mouth);
\draw[<-,gray] (4.4,1.771585)--(3.90,2.54) node[above left,text=black] {$\leq 17/S$};
\node[proofblue,below right] at (.48,.866) {$\ell_i$};
\node[above right] at (5.4,1.85) {tip};
\node[below] at (4.4,0) {$R$};
\node[below] at (2.25,0) {$x_g$};
\node[below] at (5.4,0) {$R+1$};
\node at (2.7,-.67) {(a) Fact 1: closeness to an input line};
\end{scope}
\begin{scope}[xshift=7.1cm]
\begin{scope}
\clip (0,0) rectangle (5.4,2.65);
\fill[proofblue!10] (0,-.152)--(5.4,2.17)--(5.4,2.91)--(0,.588)--cycle;
\fill[proofturq!10] (0,.88)--(5.4,.88)--(5.4,1.62)--(0,1.62)--cycle;
\fill[prooforange!10] (0,1.912)--(5.4,-.41)--(5.4,.33)--(0,2.652)--cycle;
\draw[proofblue,thick] (0,.218)--(5.4,2.54);
\draw[proofturq,thick] (0,1.25)--(5.4,1.25);
\draw[prooforange,thick] (0,2.282)--(5.4,-.04);
\end{scope}
\coordinate (q) at (2.4,1.25);
\coordinate (g) at (2.43,1.56);
\fill[black] (q) circle (2.5pt);
\fill[prooforange] (g) circle (2.5pt);
\draw[<-,gray] (g)--(1.87,2.20) node[above left,text=black] {$g$};
\draw[<-,gray] (q)--(2.60,.52) node[below,text=black] {$q$};
\node[proofblue,right] at (5.4,2.54) {$\ell_i$};
\node[proofturq,right] at (5.4,1.25) {$\ell_j$};
\node[prooforange,right] at (5.32,.01) {$\ell_k$};
\node at (2.7,-.67) {(b) Fact 2: exact concurrency};
\end{scope}
\end{tikzpicture}
\caption{The two facts used in the reverse direction. (a) The sight segment from $g$ to the tip must cross the mouth, where its vertical deviation from $\ell_i$ is at most $17/S$. The tip has vertical deviation at most $1/S$. Together these bound the deviation at $g$. (b) If $g$ sees several tips, it lies within the narrow strips around all the corresponding input lines. The integer-coefficient determinant argument proves that these lines pass through a common point $q$, although $g$ itself need not lie on them. The widths and deviations are exaggerated.}
\label{fig:guard-geometric-algebraic}
\end{figure}
\FloatBarrier

\medskip
\noindent\textbf{Fact 2 (Algebraic).} If a guard sees at least two spike tips, all the corresponding input lines pass through a common point.

\emph{Proof of Fact 2.} By Fact~1, such a guard $g$ is in $B$ and satisfies \eqref{eq:guard-necessary} for every line associated with a visible tip. Since the input lines are pairwise nonparallel, any two of these lines, say $\ell_i$ and $\ell_j$, intersect at a point $q=(x_q,y_q)$. For an additional visible tip, corresponding to a line $\ell_k$, define
\[
M_{ijk}=\begin{pmatrix}
A_i&B_i&C_i\\
A_j&B_j&C_j\\
A_k&B_k&C_k
\end{pmatrix}.
\]
It suffices to show that $\det(M_{ijk})=0$ for each such line. Indeed, adding $x_q$ times the first column of $M_{ijk}$ and $y_q$ times its second column to its third column does not change its determinant. Since $q\in\ell_i\cap\ell_j$, the first two entries of the third column become zero, and the determinant equals
\[
(A_iB_j-A_jB_i)(A_kx_q+B_ky_q+C_k).
\]
The first factor is nonzero because $\ell_i$ and $\ell_j$ are nonparallel. Thus, if $\det(M_{ijk})=0$, then $q\in\ell_k$.

To establish that $\det(M_{ijk})=0$, we add $x_g$ times the first column of $M_{ijk}$ and $y_g$ times its second column to its third column. The resulting determinant is
\[
\det\begin{pmatrix}
A_i&B_i&A_ix_g+B_iy_g+C_i\\
A_j&B_j&A_jx_g+B_jy_g+C_j\\
A_k&B_k&A_kx_g+B_ky_g+C_k
\end{pmatrix}.
\]
By Fact~1, each entry of the third column has absolute value at most $18WD/S$, while the entries in the first two columns have absolute value at most $W$. Expanding the determinant gives six terms, each containing two coefficients from the first two columns and one entry from the third. Hence its absolute value is at most
\[
6W^2\cdot\frac{18WD}{S}=\frac{108W^3D}{S}<1,
\]
where the last inequality follows from $S=1000W^3D$. As $M_{ijk}$ has integer entries and the column operations preserve its determinant, $\det(M_{ijk})$ must be exactly zero. Therefore $q\in\ell_k$. Applying this argument to every additional visible tip shows that all the corresponding lines pass through $q$, proving Fact~2.

\Needspace{6\baselineskip}
\medskip
\noindent\textbf{Completing the conversion.}
Given a guard set, we construct a hitting set by relocating each guard to a point that lies on all the input lines corresponding to the spike tips it sees. If a guard sees exactly one tip, corresponding to $\ell_i$, move it to the point $(0,f_i(0))\in\ell_i\cap B$. If it sees at least two tips, move it to the common intersection of the corresponding lines, whose existence follows from Fact~2. Figure~\ref{fig:guards-to-hitting} illustrates these two cases. Discard guards seeing no tips. Since every tip was seen by some guard in the original guard set, every input line now contains at least one relocated guard. The resulting points form a hitting set, all of whose points lie in $B$. By the first direction, we can place a guard directly at each of these points to guard the entire polygon. We use at most one point per original guard, so
\[
\OPT_{\mathrm{lines}}\leq\OPT_{\mathrm{guards}}.
\]
Together with the first direction, this proves equality of the two optima.

\begin{figure}[!htbp]
\centering
\begin{tikzpicture}[scale=1.02,font=\small,>=Stealth]
\begin{scope}
\fill[prooflight] (0,0)--(4.4,0)--(4.4,1.618)--(5.4,2.058)--(4.4,2.058)--(4.4,2.65)--(0,2.65)--cycle;
\draw[thick] (0,0)--(4.4,0)--(4.4,1.618)--(5.4,2.058)--(4.4,2.058)--(4.4,2.65)--(0,2.65)--cycle;
\draw[gray,densely dashed] (4.4,0)--(4.4,2.65);
\draw[proofblue,dashed,thick] (0,.87)--(5.4,2.058);
\coordinate (g) at (1.2,1.60);
\coordinate (p) at (2.2,1.354);
\draw[prooforange,thick] (g)--(5.4,2.058);
\draw[->,black,thick,shorten <=3pt,shorten >=3pt] (g)--(p);
\fill[prooforange] (g) circle (2.5pt) node[above left] {$g$};
\fill[proofblue] (p) circle (2.5pt) node[below right] {$(0,f_i(0))$};
\node[proofblue,below right] at (.10,.89) {$\ell_i$};
\node[above left] at (4.35,2.65) {$B$};
\node[prooforange,right] at (5.4,2.058) {$\Delta_i$};
\node[align=center] at (2.7,-.42) {(a) One visible tip};
\end{scope}
\begin{scope}[xshift=7.0cm]
\fill[prooflight] (0,0)--(4.4,0)--(4.4,.454)--(5.4,.314)--(4.4,.754)--(4.4,1.15)--(5.4,1.3)--(4.4,1.45)--(4.4,1.846)--(5.4,2.286)--(4.4,2.146)--(4.4,2.65)--(0,2.65)--cycle;
\draw[thick] (0,0)--(4.4,0)--(4.4,.454)--(5.4,.314)--(4.4,.754)--(4.4,1.15)--(5.4,1.3)--(4.4,1.45)--(4.4,1.846)--(5.4,2.286)--(4.4,2.146)--(4.4,2.65)--(0,2.65)--cycle;
\draw[gray,densely dashed] (4.4,0)--(4.4,2.65);
\draw[proofblue,dashed,thick] (0,.72)--(5.4,2.286);
\draw[proofblue,dashed,thick] (0,1.3)--(5.4,1.3);
\draw[proofblue,dashed,thick] (0,1.88)--(5.4,.314);
\coordinate (g) at (1.8,1.63);
\coordinate (q) at (2,1.3);
\foreach \y in {.314,1.3,2.286}{\draw[prooforange,thick] (g)--(5.4,\y);}
\draw[->,black,thick,shorten <=3pt,shorten >=3pt] (g)--(q);
\fill[prooforange] (g) circle (2.5pt) node[above left] {$g$};
\fill[proofblue] (q) circle (2.5pt) node[below] {$q$};
\node[above left] at (4.35,2.65) {$B$};
\node[proofblue,left] at (0,.72) {$\ell_i$};
\node[proofblue,left] at (0,1.3) {$\ell_j$};
\node[proofblue,left] at (0,1.88) {$\ell_k$};
\node[prooforange,right] at (5.4,2.286) {$\Delta_i$};
\node[prooforange,right] at (5.4,1.3) {$\Delta_j$};
\node[prooforange,right] at (5.4,.314) {$\Delta_k$};
\node[align=center] at (2.7,-.42) {(b) Several visible tips};
\end{scope}
\end{tikzpicture}
\caption{From guards to hitting points. The orange segments join a guard to the tips it sees; the dashed blue lines are the input lines. In (a), the guard is moved to a representative point on its input line. In (b), the guard is moved to the common intersection $q$ of all the corresponding input lines, whose existence is established by Fact~2. Each original guard is replaced by at most one hitting point. Spike widths and guard displacements are exaggerated for clarity; rounding offsets are omitted.}
\label{fig:guards-to-hitting}
\end{figure}
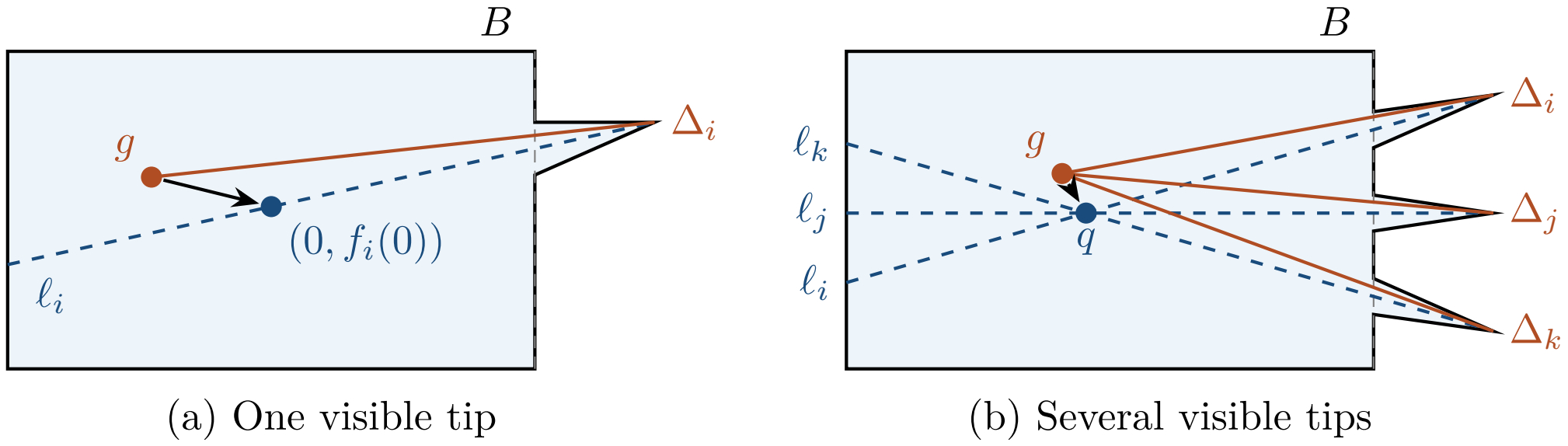

\paragraph{Integer polygon vertices and polynomial-time construction.}
Every vertex coordinate of $P$ is an integer multiple of $1/S$. Thus scaling the polygon uniformly by $S$ gives integer coordinates for every vertex. Uniform scaling preserves visibility and hence the minimum number of guards. Since $R,D=O(W^2)$, $Y=O(W^3)$, and $S=O(W^5)$, the scaled coordinates have magnitude at most $SY=O(W^8)$ and bit length $O(\log W)$. Sorting the mouths by their second coordinates gives the cyclic order of the polygon vertices. All these operations, including rounding, use exact rational arithmetic with bit length polynomial in the input size, and the construction takes polynomial time.

\paragraph{Additional geometric properties.}
Each point of $B$ sees a point on its left edge. Since $|f_i(-R)|\leq W(R+1)<Y$, the point $(-R,f_i(-R))$ lies on that edge and sees the entire spike $\Delta_i$. Hence $P$ is weakly visible from the left edge of $B$. Two points in distinct spikes both see the intersection of their corresponding input lines in $B$. Two points in the same spike see each other; a point in $B$ and a point in a spike both see any point on the corresponding line in $B$. Two points in $B$ see each other. Thus any pair can be joined inside $P$ using at most two straight segments. Uniform scaling preserves all these geometric properties.
\end{proof}

\begin{proof}[Proof of \autoref{thm:point-guarding}]
Take the hard planar Hitting Lines instances from the proof of \autoref{thm:mainfull}. Their $m$ lines are pairwise nonparallel and admit integer equations with polynomially bounded coefficients. The integer shear in Section~\ref{sec:alternative} makes all lines nonvertical, preserves the hitting optimum, and increases the coefficient bound by at most a factor of $m+1$. Apply Lemma~\ref{lem:guard-reduction} with the resulting polynomial bound $W$. The equality of optima preserves the entire hardness gap for Point Guarding. The output polygon has $3m+4$ vertices and integer coordinates of magnitude $O(W^8)$, which is polynomial in its number of vertices. Hence the output can be written in deterministic polynomial time even with unary-encoded coordinates. This proves the claimed strong NP-hardness.
\end{proof}

\section*{AI use statement}
We used OpenAI’s ChatGPT to explore proof strategies, develop parts of the mathematical arguments, and prepare explanatory text and figures. We take responsibility for the claims, proofs, and presentation of the final manuscript.

\clearpage
\bibliographystyle{unsrt}
\bibliography{main}

\end{document}

%% file: figures/dense_pattern.tex
\begin{tikzpicture}[x=.42cm,y=.40cm,font=\small]
  \draw[step=1,gray!18,very thin] (1,1) grid (12,8);
  \draw[gray!60] (.6,.6) rectangle (12.4,8.4);
  \foreach \x in {1,...,12} {
    \foreach \y in {1,...,8} {
      \pgfmathtruncatemacro{\selected}{mod(3*\x+5*\y+\x*\y,11)<6}
      \ifnum\selected=1
        \fill[proofblue!70] (\x,\y) circle (1.4pt);
      \else
        \draw[gray!35] (\x,\y) circle (1.4pt);
      \fi
    }
  }
  \foreach \x/\y/\i/\pos in {4/1/1/above left,6/7/2/above left,10/3/3/above right} {
    \fill[white] (\x,\y) circle (3.0pt);
    \fill[proofturq] (\x,\y) circle (2.6pt);
    \node[\pos,fill=white,inner sep=1pt,text=proofturq] at (\x,\y) {$z+jt_\i$};
  }
  \draw[proofturq,densely dashed] (4,1)--(6,7)--(10,3)--cycle;
  \foreach \x in {1,4,8,12} \node[below,font=\scriptsize] at (\x,.6) {\x};
  \foreach \y in {1,4,8} \node[left,font=\scriptsize] at (.6,\y) {\y};
  \begin{scope}[shift={(14.5,0)}]
    \node[anchor=west] at (0,7.9) {Prescribed pattern};
    \draw[step=1,gray!18,very thin] (0,1) grid (4,4);
    \draw[proofblue!80,thick] (1,1)--(2,4)--(4,2)--cycle;
    \foreach \x/\y/\i/\pos in {1/1/1/left,2/4/2/above,4/2/3/right}{
      \fill[proofblue] (\x,\y) circle (2pt);
      \node[\pos] at (\x,\y) {$t_\i$};
    }
    \node[align=left,anchor=west,font=\footnotesize] at (-.2,-.4) {Translate by $z=(2,-1)$;\quad dilate by $j=2$.};
  \end{scope}
  \node[font=\footnotesize,anchor=west] at (1,-.65) {\tikz\fill[proofblue!70] (0,0) circle (1.4pt);\ $A$\qquad \tikz\draw[gray!35] (0,0) circle (1.4pt);\ outside $A$};
\end{tikzpicture}

%% file: figures/vertex_clouds.tex
\begin{tikzpicture}[font=\small]
  \draw[->,gray!80] (0,.05)--(0,3.3) node[above] {height};
  \foreach \h/\y in {1/.45,2/1.20,3/1.95,4/2.70}{
    \draw[gray!60,densely dashed,rounded corners=6pt] (.78,\y-.23) rectangle (9.05,\y+.23);
    \node[left] at (.0,\y) {$h=\h$};
    \node[right] at (9.12,\y) {$v_\h$};
    \foreach \x in {1.05,1.65,2.25,2.85,3.45,4.05,4.65,5.25,5.85,6.45,7.05,7.65,8.25,8.85}
      \fill[proofblue] (\x,\y) circle (1.9pt);
  }
  \node[align=center,font=\footnotesize] at (4.9,-.68) {Same index set $B=[M]^{r-1}$ in each cloud};
  \draw[->,gray!80] (6.45,-.22)--(6.45,.31);
  \node[anchor=west] at (6.58,-.22) {$m(v_1,U)$};
\end{tikzpicture}

%% file: figures/template_marks.tex
\begin{tikzpicture}[font=\small]
  \begin{scope}[x=.36cm,y=.36cm]
    \node[font=\small\bfseries] at (6,10) {(a) Index space};
    \draw[step=1,gray!21,very thin] (0,0) grid (12,9);
    \draw[->,gray!80] (0,0)--(12.5,0) node[below] {$u_0$};
    \draw[->,gray!80] (0,0)--(0,9.3) node[left] {$u_1$};
    \foreach \x in {3,5,7,11} \node[below,font=\scriptsize] at (\x,0) {\x};
    \foreach \y in {2,3,5,8} \node[left,font=\scriptsize] at (0,\y) {\y};
    \foreach \x/\y in {11/2,7/3,5/5} \draw[->,gray!85,densely dashed] (3,8)--(\x,\y);
    \fill[black] (3,8) circle (2pt);
    \node[above right,fill=white,inner sep=1pt] at (3,8) {$Z=(3,8)$};
    \foreach \x/\y/\i/\c/\pos in {11/2/1/proofblue/above left,7/3/2/prooforange/below left,5/5/4/proofturq/above right}{
      \fill[\c] (\x,\y) circle (2.6pt);
      \node[\pos,fill=white,inner sep=1pt,text=\c] at (\x,\y) {$U_{v_\i}$};
    }
    \node[font=\footnotesize] at (6,-1.9) {$U_v=Z+jT_{e,v}$};
  \end{scope}
  \draw[->,thick,gray!75] (4.72,1.65)--(5.45,1.65);
  \begin{scope}[shift={(6.1,.02)},x=1cm,y=.85cm]
    \node[font=\small\bfseries] at (2.5,4.2) {(b) Geometric space};
    \foreach \h/\y in {1/.35,2/1.35,3/2.35,4/3.35}{
      \draw[gray!60,densely dashed,rounded corners=5pt] (.12,\y-.19) rectangle (5.0,\y+.19);
      \node[left,font=\footnotesize] at (.12,\y) {$h=\h$};
      \foreach \x in {.40,.94,1.48,2.02,2.56,3.10,4.18,4.72}
        \fill[gray!65] (\x,\y) circle (1.4pt);
      \ifnum\h=2
        \fill[gray!65] (3.46,\y) circle (1.4pt);
      \else
        \fill[gray!65] (3.64,\y) circle (1.4pt);
      \fi
    }
    \draw[black,thick] (4.396,.05)--(1.804,3.65);
    \foreach \x/\y/\i/\c/\pos in {4.18/.35/1/proofblue/below left,3.46/1.35/2/prooforange/below right,2.02/3.35/4/proofturq/above right}{
      \fill[white] (\x,\y) circle (3.2pt);
      \fill[\c] (\x,\y) circle (2.6pt);
      \node[\pos,text=\c,fill=white,inner sep=1pt,font=\footnotesize] at (\x,\y) {$m(v_\i,U_{v_\i})$};
    }
    \node[font=\footnotesize,anchor=west,fill=white,inner sep=1pt] at (2.96,2.73) {no mark hit};
    \draw[gray!80,thin,->] (3.05,2.63)--(2.79,2.40);
    \node[font=\footnotesize] at (2.5,-.46) {Schematic representation};
  \end{scope}
\end{tikzpicture}

%% file: figures/projection_intersections.tex
\begin{tikzpicture}[font=\small,x=1cm,y=1cm]
  \begin{scope}
    \node[font=\small\bfseries] at (1.8,2.75) {(a) Allowed};
    \draw[proofblue,thick] (.08,.45)--(3.5,.45);
    \draw[proofturq,thick] (.35,.1)--(2.4,2.12);
    \draw[prooforange,thick] (1.2,2.12)--(3.25,.1);
    \foreach \x/\y in {.705/.45,2.895/.45,1.8/1.529}
      \draw[fill=white,draw=gray!90] (\x,\y) circle (2pt);
    \node[align=center,font=\footnotesize] at (1.8,-.35) {New pairwise\\ intersections};
  \end{scope}
  \begin{scope}[shift={(4.1,0)}]
    \node[font=\small\bfseries] at (1.8,2.75) {(b) Forbidden};
    \draw[proofblue,thick] (.08,1.1)--(3.5,1.1);
    \draw[proofturq,thick] (.42,.05)--(3.18,2.15);
    \draw[prooforange,thick] (.42,2.15)--(3.18,.05);
    \draw[fill=white,draw=prooforange,line width=1pt] (1.8,1.1) circle (3pt);
    \node[align=center,font=\footnotesize] at (1.8,-.35) {New common point\\ of three lines};
  \end{scope}
  \begin{scope}[shift={(8.2,0)}]
    \node[font=\small\bfseries] at (1.8,2.75) {(c) Allowed};
    \draw[proofblue,thick] (.08,1.1)--(3.5,1.1);
    \draw[proofturq,thick] (.42,.05)--(3.18,2.15);
    \draw[prooforange,thick] (.42,2.15)--(3.18,.05);
    \fill[black] (1.8,1.1) circle (3pt);
    \node[fill=white,inner sep=1pt,anchor=south] at (1.8,1.23) {mark};
    \node[align=center,font=\footnotesize] at (1.8,-.35) {Existing concurrency\\ at a designated mark};
  \end{scope}
\end{tikzpicture}

%% file: figures/point_line_duality.tex
\begin{tikzpicture}[font=\small]
  \begin{scope}[x=1.12cm,y=.70cm]
    \node[font=\small\bfseries] at (1.4,5.2) {(a) Hitting Lines};
    \draw[->,gray!70] (-.18,0)--(2.48,0) node[below] {$x$};
    \draw[->,gray!70] (0,-.25)--(0,4.25);
    \node[gray!80,left] at (0,3.55) {$y$};
    \begin{scope}
      \clip (-.13,-.15) rectangle (2.2,4);
      \draw[thick,proofblue] (-.1,.9)--(2.2,3.2);
      \draw[thick,proofturq] (-.1,-.2)--(2.2,4.4);
      \draw[thick,prooforange] (-.1,-1.3)--(2.2,5.6);
    \end{scope}
    \node[anchor=west,text=proofblue,font=\footnotesize] at (2.15,3.13) {$\ell_1:y=x+1$};
    \node[anchor=south west,text=proofturq,font=\footnotesize] at (2.0,3.95) {$\ell_2:y=2x$};
    \node[anchor=south east,text=prooforange,font=\footnotesize] at (1.55,4.05) {$\ell_3:y=3x-1$};
    \fill[black] (1,2) circle (3pt);
    \node[fill=white,inner sep=1pt,anchor=west] at (1.09,1.75) {$p=(1,2)$};
  \end{scope}
  \draw[->,gray!80,thick] (5.0,1.5)--(5.8,1.5);
  \begin{scope}[shift={(6.5,1.38)},x=1.0cm,y=.88cm]
    \node[font=\small\bfseries] at (1.85,2.65) {(b) Point Line Cover};
    \draw[->,gray!70] (-.15,0)--(3.8,0) node[below] {$\xi$};
    \draw[->,gray!70] (0,-1.7)--(0,1.85) node[left] {$\eta$};
    \draw[black,thick] (.45,-1.55)--(3.6,1.6);
    \node[anchor=south west] at (3.18,1.34) {$p^*: \eta=\xi-2$};
    \foreach \x/\y/\i/\c/\v in {1/-1/1/proofblue/-1,2/0/2/proofturq/0,3/1/3/prooforange/1}{
      \fill[\c] (\x,\y) circle (3pt);
      \node[anchor=north west,font=\footnotesize,text=\c,fill=white,inner sep=1pt] at (\x+.04,\y-.07) {$\ell_\i^*=(\x,\v)$};
    }
  \end{scope}
\end{tikzpicture}